\documentclass[11pt]{article}

\usepackage{latexsym, amsmath, amssymb, amsthm}
\usepackage{url}
\newtheorem{theorem}{Theorem}
\newtheorem{lemma}{Lemma}
\newtheorem{corollary}{Corollary}

\theoremstyle{definition}
\newtheorem{definition}{Definition}
\newtheorem{remark}{Remark}

\newcommand{\Z}{\mathbf{Z}}
\newcommand{\F}{\mathbf{F}}
\newcommand{\C}{\mathbf{C}}
\newcommand{\R}{{\cal R}}
\newcommand{\X}{{\cal X}}
\newcommand{\la}{\langle}
\newcommand{\ra}{\rangle}
\newcommand{\Nm}{\mathrm{N}}
\newcommand{\tr}{\mathrm{tr}}
\newcommand{\diag}{\mathrm{diag}}

\title{Quasi-linear Fourier Transforms for Solvable Groups and for $SL_2(\F_q)$}

\author{Qi Cheng\\
School of Computer Science\\
University of Oklahoma\\
Norman, OK 73019, USA\\
{\tt qcheng@ou.edu}
}

\date{}

\begin{document}

\maketitle

\begin{abstract}
The discrete Fourier transform (DFT) of a finite group $G$ of order $n$
maps an element of the group algebra $\C[G]$ to its images under a full
set of irreducible matrix representations of $G$. For abelian groups it
can be computed with $O(n\log n)$ arithmetic operations. For general
groups the best known bound is $O(n^{\omega/2+\epsilon})$, where $\omega$
is the exponent of matrix multiplication, and whether the dependence on
$\omega$ can be removed is an open problem. In this paper, we remove the
dependence for two families of groups. First, we show that every finite
solvable group has a DFT which can be computed by a linear straight-line
program of length $O(n\log n)$. This was known for supersolvable groups
and for metabelian groups, while for solvable groups the best known
exponent was $\omega/2$. We work with twisted group algebras and take a
whole minimal normal subgroup $M$ at a time. The new ingredient is the
case where the cocycle is nondegenerate on $M$: there the algebra is the
tensor product of a matrix algebra and a twisted group algebra of the
quotient group, and the intertwining operators, which are operators of
the Weil representation, factor into monomial matrices and Fourier
transforms of elementary abelian groups, so no matrix multiplication is
needed. Second, we show that the groups $SL_2(\F_q)$ and $PSL_2(\F_q)$
have a DFT of linear complexity $O(q^3\log q) = O(n\log n)$ for every
prime power $q$. The exponents known before were $4/3$ and $\omega/2$,
and the bound answers a question of Lafferty and Rockmore. Here the
entries of all irreducible representations, in bases which are diagonal
on the unipotent subgroup, are obtained from an abelian Fourier
transform on the big Bruhat cell followed by one cyclic Fourier
transform over each of the two tori. Both results are non-uniform. The
circuits have been constructed and verified by computer for small
groups.
\end{abstract}

\section{Introduction}

Let $G$ be a finite group of order $n$, and let $\rho_1, \ldots, \rho_r$
be a full set of pairwise inequivalent irreducible matrix
representations of $G$ over the complex numbers, of degrees $d_1,
\ldots, d_r$. The discrete Fourier transform (DFT) of $G$ with respect
to this set is the linear map
$$ D : \C[G] \rightarrow \bigoplus_{i=1}^{r} \C^{d_i\times d_i},
\hspace{0.3in}
f = \sum_{g\in G} f(g) g \mapsto
\Big( \sum_{g\in G} f(g) \rho_i (g) \Big)_{1\leq i\leq r} . $$
Since $\sum_i d_i^2 = n$, the map $D$ is given by an $n\times n$ matrix.
It is an isomorphism of algebras, so it turns the multiplication in the
group algebra into multiplications of matrices. If $G$ is cyclic, $D$ is
the classical discrete Fourier transform, and the fast Fourier transform
(FFT) computes it with $O(n\log n)$ arithmetic operations. The same
bound holds for all finite abelian groups.

How fast can one compute the DFT of a non-abelian group? This question
has been studied since the work of Beth \cite{Beth84}, Clausen
\cite{Clausen89b} and Diaconis and Rockmore \cite{DiaconisRo90}. One
counts the arithmetic operations of a linear straight-line program which
computes $D$, where the representations are given for free, and takes
the best choice of the representations. An upper bound of the form
$O(n\log^c n)$ is regarded as the benchmark for high efficiency, and
$O(n\log n)$ has been called the holy grail of this area
\cite{MaslenRo03}. So far the benchmark has been reached only for a few
families of groups, among them the supersolvable groups
\cite{Baum91}, the symmetric groups \cite{Clausen89b,Maslen98} and some
of their wreath products. For all finite groups, the best bound is
$O(n^{\omega/2+\epsilon})$, proved by Umans \cite{Umans19} after earlier
work with Hsu \cite{HsuUm19}, where $\omega$ is the exponent of matrix
multiplication. This bound is of the form $n^{1+o(1)}$ only if
$\omega = 2$. Both papers ask whether the dependence on $\omega$ can be
removed. The question has become more pressing recently. Two
manuscripts released by OpenAI in the autumn of 2026
\cite{OpenAI26a,OpenAI26b}, which were generated by an AI system and
have not been refereed, claim that $\omega \leq 9/4$, and that in fact
$\omega = 9/4$. If the second claim is correct, then a bound with the
exponent $\omega/2$ is a bound with the exponent $9/8$, and no progress
on matrix multiplication can bring it to exponent one.

In this paper, we remove the dependence on $\omega$ for two families of
groups: the solvable groups, and the groups $SL_2(\F_q)$ and
$PSL_2(\F_q)$. For both families we obtain the bound $O(n\log n)$.

\subsection{Summary of results}

We use the following model of computation, which is the usual one in
this area \cite{BurgisserCl97}. A linear straight-line program computes
linear forms of its inputs by additions, subtractions and
multiplications by constants. The constants can be any complex numbers
and cost nothing. The linear complexity $L(\Phi)$ of a linear map $\Phi$
is the length of the shortest linear straight-line program computing
$\Phi$. The precise definitions are in Section~\ref{preliminaries}. All
logarithms in this paper are to the base $2$.

Let $c(A)$ denote the linear complexity of the DFT of a finite abelian
group $A$, and let $C_p$ be the cyclic group of order $p$. We fix a
constant $\kappa$ such that
$$ c(C_p) \leq \kappa\, p \log p \hspace{0.3in}\mbox{for every prime } p. $$
Such a constant exists, since a DFT of prime length can be reduced to a
cyclic convolution of length a power of two \cite{Rader68,Bluestein70}.
Our first result is

\begin{theorem}\label{solvable}
Let $G$ be a finite solvable group of order $n$. Then $G$ has a full set
of irreducible matrix representations over $\C$ such that the
corresponding DFT $D$ satisfies
$$ L(D) \leq (\kappa + 4)\, n \log n . $$
More generally, for every $2$-cocycle $\alpha$ of $G$ with values in
$\C^*$, the twisted group algebra $\C^\alpha [G]$ has an isomorphism onto
a direct product of matrix algebras with linear complexity at most
$(\kappa + 4)\, n\log n$.
\end{theorem}

Note that $O(n\log n)$ was known for supersolvable groups
\cite{Baum91} and for metabelian groups \cite{Clausen89a}. For solvable
groups the known bound was $O(n^{\omega/2+\epsilon})$
\cite{Beth84,ClausenBa93,HsuUm19}. In the classical approach one climbs
a composition series of $G$. At a normal subgroup $H$ of prime index $p$
one computes $p$ DFTs of $H$ and then multiplies the results by
intertwining matrices between conjugate representations of $H$. In
general these are dense matrices, and this is where $\omega$ enters. We
proceed differently. We take a minimal normal subgroup $M$ of $G$, which
is an elementary abelian $p$-group, and reduce the problem to groups of
order at most $n/|M|$. The price is that the group algebras become
twisted group algebras, which is the reason why Theorem~\ref{solvable}
is stated for them. A cocycle $\alpha$ defines an alternating form on
$M$, and since $M$ is minimal, the form is either trivial or
nondegenerate. In the first case the reduction is Clifford theory for an
abelian normal subgroup and costs one DFT of $M$ for each coset of $M$.
The second case is the new part. There $\C^\alpha [G]$ is isomorphic to
the tensor product of a matrix algebra of degree $d = \sqrt{|M|}$ and a
twisted group algebra of $G/M$. The intertwining matrices are still
there. However, they are operators of the Weil representation of the
symplectic group of $M$, and we show that each of them is a product of a
monomial matrix, a Fourier transform of an elementary abelian $p$-group
on a part of the coordinates, and another monomial matrix. Hence each
of them can be applied to a vector with $O(d\log d)$ operations, and no
matrix multiplication is needed.

Our second result concerns the groups $SL_2(\F_q)$, which are the
simplest finite groups of Lie type. Let $c(m) = c(\Z/m)$, and let
$c_+ (q)$ be the linear complexity of the DFT of the additive group of
$\F_q$.

\begin{theorem}\label{sl2}
Let $q$ be a prime power, $G = SL_2(\F_q)$ and $n = |G| = q^3 - q$.
Let $U$ be the subgroup of upper unitriangular matrices. There is a full
set $\R$ of irreducible matrix representations of $G$ over $\C$, all of
them diagonal on $U$, such that the corresponding DFT $D$ satisfies
$$ L(D) \leq 3q(q-1)\, c_+ (q) + (q-1)^2 \big( c(q-1) + c(q+1) \big)
+ 9q^3 . $$
In particular, $L(D) = O(q^3 \log q) = O(n\log n)$.
\end{theorem}

\begin{corollary}\label{psl2}
For every prime power $q$, the group $PSL_2(\F_q)$ has a DFT of linear
complexity $O(q^3\log q) = O(n\log n)$.
\end{corollary}

The best bounds known before were $O(n^{4/3})$ \cite{LaffertyRo92,
MaslenRo00} and $O(n^{\omega/2+\epsilon})$ \cite{HsuUm19}. Lafferty and
Rockmore asked whether the DFT of $SL_2(\F_q)$ can be computed with
$O(q^3\log q)$ operations \cite[Open Question 6.5]{LaffertyRo92}.
Theorem~\ref{sl2} answers the question affirmatively; see
Remark~\ref{twolinear} for their model of computation. The idea of the
proof is as follows. Every element of $G$ outside the Borel subgroup can
be written uniquely as $u(b_1) t(a) w u(b_2)$, where $u(b)$ is a
unitriangular matrix, $t(a)$ is a diagonal matrix and $w$ is the Weyl
element. We first apply the DFT of the abelian group $\F_q^3$ in the
coordinates $(b_1, a, b_2)$. Then, for each pair of nontrivial
characters of $U$, the entries of all irreducible representations at
the corresponding position are obtained by reading the result along a
curve, followed by one cyclic DFT over the split torus, of length
$q-1$, and by reading it along a second curve, followed by one cyclic
DFT over the non-split torus, of length $q+1$. The reason is that the
matrix entries of $w$ in such bases are Kloosterman sums twisted by the
characters of the two tori.

The DFT is the main tool to multiply two elements of a group algebra.
From Theorem~\ref{solvable} we obtain

\begin{corollary}\label{multiplication}
Let $G$ be a finite solvable group of order $n$ whose irreducible
complex representations have degrees $d_1, \ldots, d_r$. Then two
elements of $\C[G]$ can be multiplied with
$$ O(n\log n) + \sum_{i=1}^r M(d_i) $$
arithmetic operations, where $M(d)$ is the number of arithmetic
operations needed to multiply two $d\times d$ matrices.
\end{corollary}

So for solvable groups the transform is no longer the bottleneck of the
multiplication in the group algebra. What remains is the cost of the
block matrix products.

We should point out what our results do not give. They are non-uniform:
we prove that short straight-line programs exist, but we do not study
the cost of constructing them in this paper. The representations in
Theorem~\ref{solvable} are not adapted to a chain of subgroups of $G$.
The constants in the bounds are not optimized.

The proofs are elementary, in the sense that they use only classical
facts from the representation theory of finite groups. We have
implemented both constructions and verified the resulting circuits on
small groups. The results are reported in Section~\ref{experiments}.

This paper is organized as follows. In Section~\ref{previous} we review
the previous work. In Section~\ref{preliminaries} we define the model of
computation and the twisted group algebras. In Section~\ref{solvablesec}
we prove Theorem~\ref{solvable} and Corollary~\ref{multiplication}. In
Section~\ref{sl2sec} we prove Theorem~\ref{sl2} and
Corollary~\ref{psl2}. Section~\ref{experiments} describes the computer
verification. We conclude this paper with a discussion section.

\section{Previous work}\label{previous}

\subsection{Abelian groups and lower bounds}

For a cyclic group of order $2^k$ the fast Fourier transform of Cooley
and Tukey \cite{CooleyTu65} needs $O(n\log n)$ operations. Rader
\cite{Rader68} and Bluestein \cite{Bluestein70} reduced a DFT of
arbitrary length to a cyclic convolution with a fixed vector, which
gives $O(n\log n)$ for every cyclic group, and hence for every finite
abelian group. Baum, Clausen and Tietz \cite{BaumCl91b} proved that the
DFT of a finite abelian group $A$ has linear complexity at most
$8|A|\log |A|$, using only constants of absolute value at most $2$.

No superlinear lower bound is known in the model with arbitrary
constants. If the constants are bounded in absolute value,
Morgenstern \cite{Morgenstern73} proved a lower bound of order $n\log
n$ for the cyclic DFT by a volume argument. Baum and Clausen
\cite{BaumCl91a} extended it to all finite groups: every DFT of a group
$G$ needs more than $\frac{1}{4}|G|\log |G|$ operations if the constants
have absolute value at most $2$. This is why $O(n\log n)$ is the natural
target.

\subsection{General groups}

The study of the complexity of the DFT for arbitrary finite groups
started with Beth \cite{Beth84}, Clausen \cite{Clausen89b}, and Diaconis
and Rockmore \cite{DiaconisRo90}. Their algorithms use a chain of
subgroups and representations which are adapted to the chain, and they
reduce the DFT of a group to several DFTs of a subgroup. This approach
was developed into the separation of variables technique by Maslen and
Rockmore \cite{MaslenRo97} and by Maslen, Rockmore and Wolff
\cite{MaslenRoWo18a}. It gives good bounds for many families of groups.
For the symmetric group $S_m$, Clausen \cite{Clausen89b} obtained a
bound of order $m^3\, m!$, and Maslen \cite{Maslen98} improved it to
$O(m^2\, m!)$; both are of the form $O(n\log^c n)$. For supersolvable
groups, Baum \cite{Baum91} proved the bound $8.5\, n\log n$. For
groups of Lie type the bounds obtained in this way have exponents
greater than one. Maslen, Rockmore and Wolff \cite{MaslenRoWo18b} write
that the benchmark $O(|G|\log^c |G|)$ has been achieved only for several
explicit families of groups.

A different line of work started with Hsu and Umans \cite{HsuUm19}, who
reduce the DFT of $G$ to DFTs of a subgroup $H$ together with fast
matrix multiplications, and obtained exponent $\omega/2$ for solvable
groups and for finite groups of Lie type. Umans \cite{Umans19} then
proved the bound $O(n^{\omega/2+\epsilon})$ for all finite groups. His
proof uses the classification of finite simple groups. With the refereed
bound $\omega < 2.372$ \cite{WilliamsXuXuZh24} the exponent is about
$1.19$. These algorithms have exponent one if and only if $\omega = 2$.
The open problems stated in both papers include the question whether
the dependence on $\omega$ can be removed, or whether an exponent-one
algorithm for a certain family of groups would imply $\omega = 2$. Our
results show that, for the families considered here, the dependence can
be removed.

We should mention two recent manuscripts on the value of $\omega$,
which were released by OpenAI and were generated by an AI system. The
first one \cite{OpenAI26a}, dated October 2026, claims that $\omega
\leq 9/4$ over the complex numbers. Several expositions of this upper
bound by other authors have appeared since, for example \cite{Pass26}.
The second one \cite{OpenAI26b}, dated November 2026, claims a matching
lower bound, so that $\omega = 9/4$ over every field. As far as we
know, none of these manuscripts has been refereed, and the lower bound
has not been verified independently. If $\omega \leq 9/4$, then the
exponent $\omega/2$ of the general bound is at most $9/8$. If $\omega =
9/4$, then the bound $O(n^{\omega/2+\epsilon})$ of
\cite{HsuUm19,Umans19} has the exponent $9/8$, whatever progress is
made on matrix multiplication. The
results of this paper do not depend on these claims: our bounds do not
involve $\omega$.

\subsection{Solvable groups}

For solvable groups, the algorithm of Beth \cite{Beth84,Beth87} and of
Clausen and Baum \cite{ClausenBa93} uses a composition series. Let $H$
be a normal subgroup of $G$ of prime index $p$. As described in
\cite{Umans19}, a DFT of $G$ is computed by $p$ DFTs of $H$ and
$O(p\log p)\cdot \sum_{\sigma} (\dim \sigma)^{\omega + \epsilon}$
further operations, where $\sigma$ runs over the irreducible
representations of $H$. The second term comes from the multiplications
by intertwining matrices. This gives exponent $\omega/2$; another proof
of this exponent is given in \cite{HsuUm19}. If $G$ is supersolvable,
the representations can be chosen to be monomial and the intertwining
matrices are monomial as well, and this leads to Baum's theorem
\cite{Baum91}. Clausen \cite{Clausen89a} proved an $O(n\log n)$ bound
for metabelian groups. Rockmore \cite{Rockmore90} studied extensions
with an abelian quotient; his general bound is stated under the
simplifying assumption that the exponent of matrix multiplication is
$2$. For the extraspecial $2$-groups, Baum and Clausen \cite{BaumCl91a}
proved bounds of order $n\log n$ from above and from below. P\"{u}schel,
R\"{o}tteler and Beth \cite{PuschelRoBe99} describe how to construct
fast Fourier transforms for solvable groups recursively, without an
operation count for the general case. The cost of constructing the
representations of a solvable group was studied by Clausen and
M\"{u}ller \cite{ClausenMu04}. We are not aware of any bound for all
solvable groups which does not depend on $\omega$.

The tools in our proof are classical. Clifford theory for a normal
subgroup and its formulation with projective representations, or
twisted group algebras, can be found in \cite{CurtisRe81,Karpilovsky85}.
The case where a character of a normal subgroup is fully ramified was
studied by Isaacs \cite{Isaacs73}. The intertwining operators which
occur in this case form the Weil representation
\cite{Weil64,Gerardin77}. That such an operator is a product of
monomial matrices and a partial Fourier transform is the Bruhat
decomposition of the symplectic group. Gurevich and Hadani
\cite{GurevichHa09} used it for $SL_2(\F_p)$ to apply an operator of the
Weil representation with $O(p\log p)$ operations. What seems to be new
in our paper is the use of this factorization inside the DFT of a
group, together with a recursion in which no other intertwining
operators occur.

There is also a large literature on quantum Fourier transforms for
non-abelian groups, where the cost is the number of quantum gates. Moore,
Rockmore and Russell \cite{MooreRoRu06} gave efficient quantum circuits
for several classes of groups, under conditions which bound the size of
the intertwining operators. Murairi et al.~\cite{MurairiEtAl24}
construct explicit quantum circuits for some small groups, among them
the binary tetrahedral group $SL_2(\F_3)$. The intertwining matrices which appear there for the groups of order
$24$ and $108$ are instances of the operators in our
Lemma~\ref{weil} for $d = 2$ and $d = 3$. We are not aware of a general
statement.

\subsection{The group $SL_2(\F_q)$}

Lafferty and Rockmore \cite{LaffertyRo92} proved that the DFT of
$SL_2(\F_q)$ can be computed with $O(q^4\log q)$ operations, which is
$O(n^{4/3}\log n)$, and they reported numerical experiments. Their
algorithm uses the Bruhat decomposition, and for the principal series
it uses a fast Fourier transform over the diagonal subgroup. They asked
whether $O(q^3\log q)$ is possible. Maslen and Rockmore
\cite{MaslenRo00} improved the bound to $O(q^4) = O(n^{4/3})$ for odd
$q$ by their double coset method. Hsu and Umans \cite{HsuUm19} obtained the exponent
$\omega/2$, and they remark that the previous best algorithm for
$SL_2(\F_q)$ had exponent $4/3$ despite being the focus of significant
effort. Maslen, Rockmore and Wolff \cite{MaslenRoWo18b} call
$SL_2(\F_p)$ a particularly interesting and thorny special case.
Table~\ref{sl2table} summarizes the bounds.

\begin{table}[h]
\begin{center}
\begin{tabular}{|l|l|l|}
\hline
bound for the DFT of $SL_2(\F_q)$ & exponent & source \\
\hline
$O(q^4\log q)$ & $4/3$ & Lafferty and Rockmore \cite{LaffertyRo92} \\
$O(q^4)$, $q$ odd & $4/3$ & Maslen and Rockmore \cite{MaslenRo00} \\
$O(n^{\omega/2+\epsilon})$ & $\omega/2$ & Hsu and Umans \cite{HsuUm19} \\
$O(q^3\log q)$ & $1$ & this paper \\
\hline
\end{tabular}
\end{center}
\caption{Upper bounds for the linear complexity of the DFT of
$SL_2(\F_q)$, $n = q^3 - q$.}\label{sl2table}
\end{table}

The formulas which we use are classical. In a basis which is diagonal on
the unipotent subgroup, the matrix of the Weyl element is given by sums
of Kloosterman type over the split torus or over the norm one subgroup
of $\F_{q^2}^*$. They are the finite field analogues of the Bessel
functions, and go back to Gelfand and Graev \cite{GelfandGr62}; see
also the book of Piatetski-Shapiro \cite{Piatetski83}. We derive them
again in Section~\ref{sl2sec}, because we need the exact normalizations
for $SL_2$. In the special case of diagonal entries, the two identities
(\ref{batchP}) and (\ref{batchC}) on which our algorithm is based are the
homomorphisms from the Hecke algebra of the Gelfand--Graev
representation to the group algebras of the two tori. Such
homomorphisms exist for every finite reductive group by a theorem of
Curtis \cite{Curtis93}, and they are written down for $SL_2(\F_q)$, $q$ odd, in
\cite{Curtis15}. We are not aware of any work which uses them to bound
the complexity of the DFT. A recent preprint of Bruinsma et
al.~\cite{BruinsmaEtAl26} constructs a quantum circuit of polylogarithmic
size for the quantum Fourier transform of $GL_2(\F_q)$, in which a
similar structure appears: a transform over $\F_q^*$, a case
distinction on whether a quadratic polynomial splits, and a transform
over one of the two tori. It gives no bound for the classical problem.

\section{Preliminaries}\label{preliminaries}

\subsection{Linear straight-line programs}

\begin{definition}
Let $K$ be a field. A linear straight-line program over $K$ with inputs
$x_1, \ldots, x_n$ is a sequence of instructions. The $i$-th instruction
is
$$ v_i \leftarrow v_j + v_k, \hspace{0.2in}
v_i \leftarrow v_j - v_k \hspace{0.2in}\mbox{or}\hspace{0.2in}
v_i \leftarrow c \cdot v_j , $$
where $v_j$ and $v_k$ are inputs or variables computed by earlier
instructions, and $c\in K$ is a constant. Every variable is a linear
form in the inputs. The program computes a linear map $\Phi : K^n
\rightarrow K^m$, if every coordinate of $\Phi$ is, up to the sign,
one of the inputs or one of the variables, or is zero. The length of the
program is the number of its instructions, where multiplications by
$-1$ are not counted. The length of the shortest linear straight-line
program computing $\Phi$ is called the linear complexity of $\Phi$ and
is denoted by $L(\Phi)$.
\end{definition}

The constants $c$ are free. In particular they may depend on $n$ in an
arbitrary way, so the model is non-uniform. We will use the following
simple facts without further comment. Permutations of the inputs or of
the outputs cost nothing. If $\Phi$ and $\Psi$ can be composed, then
$L(\Phi\Psi) \leq L(\Phi) + L(\Psi)$. The complexity of a direct sum of
maps is at most the sum of the complexities. A diagonal matrix of size
$m$ has complexity at most $m$, and a monomial matrix, which is a
product of a diagonal matrix and a permutation matrix, has complexity
at most $m$ as well. If a linear map is given by a square invertible
matrix $A$, then $L(A^T) = L(A)$, where $A^T$ is the transpose of $A$.
This is the transposition principle \cite[Chapter 13]{BurgisserCl97}:
one reverses all the edges of the graph of the computation. The
multiplications by constants are kept, and for a square invertible
matrix the number of the additions does not change, since the numbers
of the inputs and of the outputs are equal.

\subsection{Abelian groups}

Let $A$ be a finite abelian group and $K$ a field which contains the
roots of unity of order $|A|$ and whose characteristic does not divide
$|A|$. The DFT of $A$ is the map $(f_a)_{a\in A} \mapsto ( \sum_{a}
f_a \chi (a) )_{\chi}$, where $\chi$ runs over the characters of $A$.
Its matrix is the character table of $A$. Let $c(A)$ be its linear
complexity. For two abelian groups $A$ and $B$ we have
$c(A\times B) \leq |B| c(A) + |A| c(B)$, because the DFT of $A\times B$
is the tensor product of the DFTs of $A$ and $B$. Let $\kappa =
\kappa_K$ be a constant such that $c(C_p) \leq \kappa\, p\log p$ for all
primes $p$ different from the characteristic of $K$. Then
\begin{equation}\label{kappa}
c(C_p^j) \leq j p^{j-1} c(C_p) \leq \kappa\, p^j \log p^j
\end{equation}
for all $j\geq 1$. For $K = \C$ such a constant exists, as explained in
the introduction. For other fields, the results of
Section~\ref{solvablesec} are statements relative to this constant. By the theorem of Baum, Clausen and Tietz
\cite{BaumCl91b} we also have $c(A) = O(|A|\log |A|)$ for all finite
abelian groups $A$ over $\C$.

\subsection{Twisted group algebras}

Let $Q$ be a finite group and $K$ a field. A $2$-cocycle of $Q$ with
values in $K^*$ is a function $\alpha : Q\times Q\rightarrow K^*$ such
that $\alpha (a,b)\alpha (ab, c) = \alpha (a, bc) \alpha (b,c)$ for all
$a,b,c\in Q$. In this paper all cocycles are normalized, i.e.
$\alpha (1,q) = \alpha (q,1) = 1$ for all $q\in Q$. This is no
restriction: for an arbitrary cocycle we have $\alpha (1,q) = \alpha
(q,1) = \alpha (1,1)$, and the cocycle $\alpha / \alpha (1,1)$ is
normalized and defines the same algebra with the basis vectors divided
by $\alpha (1,1)$. In our constructions this scalar can be merged with
the first diagonal matrix. The twisted group
algebra $K^\alpha [Q]$ is the $K$-vector space with basis $(u_q)_{q\in
Q}$ and the multiplication
$$ u_a u_b = \alpha (a,b)\, u_{ab} . $$
It is an associative algebra with the unit $u_1$. If $\alpha = 1$, it
is the group algebra $K[Q]$. For a subgroup $S$ of $Q$ we write
$K^\alpha [S]$ for the subalgebra spanned by the $u_s$, $s\in S$. An
element $f = \sum_q f(q) u_q$ is identified with the vector
$(f(q))_{q\in Q}$.

Throughout Section~\ref{solvablesec}, $K$ is an algebraically closed
field whose characteristic does not divide $|Q|$. Then $K^\alpha [Q]$ is
semisimple, by the same argument as for group algebras
\cite{Karpilovsky85}, and hence isomorphic to a direct product of matrix
algebras over $K$.

\begin{definition}
The linear complexity $L(K^\alpha [Q])$ of the twisted group algebra
$K^\alpha [Q]$ is the minimum of $L(\Phi)$ over all isomorphisms of
algebras
$$ \Phi : K^\alpha [Q] \rightarrow M_{d_1} (K) \times \cdots \times
M_{d_r} (K), $$
where the linear map $\Phi$ is written in the basis $(u_q)_{q\in Q}$ of
$K^\alpha [Q]$ and in the basis of the matrix units on the right hand
side.
\end{definition}

If $\alpha = 1$ and $\Phi$ is such an isomorphism, then the components
of $\Phi$, restricted to $Q$, form a full set of pairwise inequivalent
irreducible matrix representations $\rho_i$ of $Q$, and $\Phi (f) =
(\sum_q f(q) \rho_i (q))_i$. Conversely every DFT of $Q$ is such an
isomorphism. So $L(K[Q])$ is the minimum of the linear complexities of
all the DFTs of $Q$.

The elements $u_q$ are invertible. Let $M$ be a normal subgroup of $Q$.
For $s\in Q$, the conjugation by $u_s$ is an automorphism of the algebra
$K^\alpha [M]$, and for $m\in M$
\begin{equation}\label{conj}
u_s u_m u_s^{-1} = c_s (m)\, u_{sms^{-1}},
\hspace{0.3in}
c_s (m) = \frac{\alpha (s,m)}{\alpha (sms^{-1}, s)} .
\end{equation}
Indeed, both $u_s u_m$ and $u_{sms^{-1}} u_s$ are multiples of
$u_{sm}$, with the factors $\alpha (s,m)$ and $\alpha (sms^{-1}, s)$.

\subsection{Commutative twisted group algebras}

Let $K$ be algebraically closed of characteristic not dividing $|Q|$,
and let $L$ be an abelian subgroup of $Q$ such that $u_a u_b = u_b u_a$
for all $a, b\in L$. Then $K^\alpha [L]$ is a commutative semisimple
algebra of dimension $|L|$, so it has exactly $|L|$ homomorphisms of
algebras $\xi : K^\alpha [L] \rightarrow K$. We call them the characters
of $K^\alpha [L]$. They are the functions with $\xi (u_a) \xi (u_b) =
\alpha (a,b) \xi (u_{ab})$. Fix one of them, $\xi_0$. For a character
$\eta$ of the group $L$ the function $\xi_0\eta$ with $(\xi_0\eta) (u_a)
= \xi_0 (u_a) \eta (a)$ is a character of $K^\alpha [L]$, and all the
characters of $K^\alpha [L]$ are obtained in this way. Hence for a
vector $(f_a)_{a\in L}$,
\begin{equation}\label{chartransform}
\Big( \sum_{a\in L} f_a\, \xi (u_a) \Big)_{\xi}
\end{equation}
is the DFT of the group $L$ applied to the vector $(f_a \xi_0
(u_a))_{a\in L}$. So the map (\ref{chartransform}) has linear complexity
at most $c(L) + |L|$. For a character $\xi$ let
$$ e_\xi = \frac{1}{|L|} \sum_{a\in L} \xi (u_a)^{-1} u_a . $$
Then $u_a e_\xi = \xi (u_a) e_\xi$ for all $a\in L$, and the $e_\xi$ are
pairwise orthogonal idempotents whose sum is $1$.

\section{Solvable groups}\label{solvablesec}

In this section we prove the following theorem.
Theorem~\ref{solvable} is the case $K = \C$.

\begin{theorem}\label{solvablegeneral}
Let $K$ be an algebraically closed field, $Q$ a finite solvable group
whose order $n$ is not divisible by the characteristic of $K$, and
$\alpha$ a normalized $2$-cocycle of $Q$ with values in $K^*$. Then
$$ L(K^\alpha [Q]) \leq (\kappa + 4)\, n\log n, $$
where $\kappa = \kappa_K$ is the constant in (\ref{kappa}).
\end{theorem}

The proof is by induction on $n$. In each step we take a minimal normal
subgroup $M$ of $Q$. Since $Q$ is solvable, $M$ is an elementary abelian
$p$-group for a prime $p$.

\subsection{The commutator form}

Let $M$ be an abelian normal subgroup of $Q$. For $m, m'\in M$ define
$$ \la m, m'\ra = \frac{\alpha (m,m')}{\alpha (m',m)},
\hspace{0.3in}\mbox{so that}\hspace{0.3in}
u_m u_{m'} = \la m, m'\ra\, u_{m'} u_m . $$

\begin{lemma}\label{dichotomy}
The map $\la\ ,\ \ra : M\times M\rightarrow K^*$ is multiplicative in
both variables, $\la m, m\ra = 1$, $\la m,m'\ra \la m', m\ra = 1$, and
$\la sms^{-1}, sm's^{-1}\ra = \la m,m'\ra$ for all $s\in Q$. The radical
$M_0 = \{ m\in M : \la m, m'\ra = 1 \mbox{ for all } m'\in M\}$ is a
normal subgroup of $Q$. Hence if $M$ is a minimal normal subgroup of
$Q$, then either $M_0 = M$ or $M_0 = \{1\}$.
\end{lemma}

\begin{proof}
We have $u_m u_{m'} u_m^{-1} = \la m,m'\ra u_{m'}$. The conjugation by
$u_m$ is an automorphism of algebras. Applying it to $u_{m'} u_{m''} =
\alpha (m',m'') u_{m'm''}$ we get $\la m,m'\ra \la m,m''\ra = \la m,
m'm''\ra$. The two symmetry relations are clear from the definition, and
they give the multiplicativity in the first variable. Applying the
conjugation by $u_s$ to $u_m u_{m'} = \la m,m'\ra u_{m'} u_m$ and using
(\ref{conj}) on both sides, we get the invariance under $Q$, since the
scalars $c_s (m) c_s (m')$ cancel. So $M_0$ is a subgroup of $M$ which
is normal in $Q$.
\end{proof}

We call the form trivial if $M_0 = M$, and nondegenerate if $M_0 =
\{1\}$. If the form is trivial, the algebra $K^\alpha [M]$ is
commutative. If $M$ is an elementary abelian group of order $p^k$, then
the values of the form are $p$-th roots of unity, and the form is an
alternating bilinear form on the $\F_p$-vector space $M$ after a
primitive $p$-th root of unity is fixed.

\subsection{The first step: the form is trivial}

Let $M$ be an abelian normal subgroup of $Q$ on which the form is
trivial. The group $Q$ acts on the characters of $K^\alpha [M]$ by
$(s\cdot \xi) (x) = \xi (u_s^{-1} x u_s)$, and $u_s e_\xi u_s^{-1} =
e_{s\cdot \xi}$. The elements of $M$ act trivially. For a character
$\lambda$ let $T = T_\lambda$ be its stabilizer in $Q$, which contains
$M$. Let $X$ be a set of representatives of the left cosets of $T$ in
$Q$, so that the orbit of $\lambda$ is $\{ x\cdot \lambda : x\in X\}$,
and let $S$ be a set of representatives of the cosets of $M$ in $T$
with $1\in S$.

\begin{lemma}\label{stepA}
\begin{enumerate}
\item The space $e_\lambda K^\alpha [T]$ is an algebra with the unit
$e_\lambda$ and the basis $(e_\lambda u_s)_{s\in S}$. We have
$(e_\lambda u_s) (e_\lambda u_t) = \beta (s,t)\, e_\lambda u_r$, where
$st = mr$ with $m\in M$, $r\in S$, and $\beta (s,t) = \alpha (s,t)
\lambda (u_m) / \alpha (m,r)$. So it is a twisted group algebra
$K^\beta [T/M]$.
\item Let $\lambda_1, \ldots, \lambda_h$ be representatives of the
orbits of $Q$ on the characters of $K^\alpha [M]$, with stabilizers
$T_i$, sets of representatives $X_i$ and $S_i$ as above, and $r_i = [Q
: T_i]$. Then the map
$$ \Psi : K^\alpha [Q] \rightarrow \prod_{i=1}^h M_{r_i} \big(
e_{\lambda_i} K^\alpha [T_i] \big),
\hspace{0.3in}
f\mapsto \Big( \big( e_{\lambda_i} u_x^{-1} f u_y e_{\lambda_i}
\big)_{x,y\in X_i} \Big)_{1\leq i\leq h} $$
is an isomorphism of algebras.
\item In the bases $(u_q)$ and $(e_{\lambda_i} u_s)_{s\in S_i}$, the
latter in every entry of the matrices, the matrix of $\Psi$ is, after
permutations of the rows and of the columns, a direct sum of $n/|M|$ blocks of size $|M|$,
and each block is the product of a diagonal matrix, the character table
of $M$ and a diagonal matrix. Hence
$L(\Psi) \leq \frac{n}{|M|} \big( c(M) + 2|M| \big)$.
\item We have $\sum_i r_i^2\, |T_i/M| = n$ and
$$ L(K^\alpha [Q]) \leq \frac{n}{|M|}\, c(M) + 2n + \sum_{i=1}^h r_i^2
\cdot L(K^{\beta_i} [T_i/M]) . $$
\end{enumerate}
\end{lemma}

\begin{proof}
(1) For $s\in T$ we have $u_s e_\lambda = e_{s\cdot \lambda} u_s =
e_\lambda u_s$, so $e_\lambda$ is central in $K^\alpha [T]$. The
algebra $K^\alpha [T]$ is a free left module over $K^\alpha [M]$ with
the basis $(u_s)_{s\in S}$, and $e_\lambda K^\alpha [M] = K e_\lambda$.
Hence the elements $e_\lambda u_s$ form a basis of $e_\lambda K^\alpha
[T]$. If $st = mr$, then $u_s u_t = \alpha (s,t) u_{mr}$ and $u_m u_r =
\alpha (m,r) u_{mr}$, so
$$ e_\lambda u_s u_t = \alpha (s,t) \alpha (m,r)^{-1} e_\lambda u_m u_r
= \alpha (s,t) \alpha (m,r)^{-1} \lambda (u_m)\, e_\lambda u_r . $$

(2) Consider one orbit and write $e = e_\lambda$. The entries lie in
$e K^\alpha [T]$, since $e u_q e = e\, e_{q\cdot \lambda} u_q$ vanishes
for $q\not\in T$. For $f, g\in K^\alpha [Q]$,
$$ \sum_{z\in X} (e u_x^{-1} f u_z e)(e u_z^{-1} g u_y e)
= e u_x^{-1} f \Big( \sum_{z\in X} e_{z\cdot \lambda} \Big) g u_y e
= e u_x^{-1} f e_O\, g u_y e , $$
where $e_O = \sum_{z\in X} e_{z\cdot \lambda}$ is the sum over the
orbit. It is a central idempotent of $K^\alpha [Q]$, because the
conjugation by every $u_s$ permutes its summands. Since $e u_x^{-1}
e_O = u_x^{-1} e_{x\cdot\lambda} e_O = e u_x^{-1}$, the right hand side
equals $e u_x^{-1} f g u_y e$. So each component of $\Psi$ is
multiplicative. We have $\Psi (1) = 1$, because $e u_x^{-1} u_y e =
u_x^{-1} e_{x\cdot \lambda} e_{y\cdot \lambda} u_y$. The map $\Psi$ is
injective: if all components of $\Psi (f)$ vanish, then $e_\mu f e_\nu =
0$ for all characters $\mu, \nu$ in a common orbit. For $\mu$ and $\nu$
in different orbits, $e_\mu f e_\nu = 0$ as well, since $e_\mu = e_\mu
e_{O}$ for the orbit $O$ of $\mu$, and $e_O$ is central and $e_O e_\nu =
0$. So $f = \sum_{\mu,\nu} e_\mu f e_\nu = 0$. The dimensions on both
sides are equal:
$$ \sum_i r_i^2\, |T_i/M| = \sum_i r_i \cdot \frac{n}{|M|} = n, $$
since $r_i |T_i| = n$ and the orbits partition the $|M|$ characters.

(3) Let $f$ be supported on one coset $Mq_0$. Then $f = \varphi
u_{q_0}$ with
$$ \varphi = \sum_{a\in M} f(aq_0)\, \alpha (a,q_0)^{-1} u_a \in K^\alpha
[M] . $$
For a character $\mu = x\cdot \lambda_i$ we have
$e_\mu f = \mu (\varphi)\, e_\mu u_{q_0}$, and $e_\mu u_{q_0} e_\nu =
e_\mu e_{q_0\cdot \nu} u_{q_0}$ vanishes unless $\nu = q_0^{-1}\cdot
\mu$. The entry $(x,y)$ of the $i$-th component of $\Psi (f)$ is
$u_x^{-1} (e_\mu f e_\nu) u_y$ with $\mu = x\cdot \lambda_i$ and $\nu =
y\cdot \lambda_i$. So for every $\mu$ there is exactly one nonzero
entry in the row $x$, namely the entry $(x,y)$ with $y\cdot \lambda_i =
q_0^{-1} \cdot \mu$, and it equals
$$ \mu (\varphi)\cdot e_{\lambda_i} u_x^{-1} u_{q_0} u_y . $$
Here $u_x^{-1} u_{q_0} u_y$ is a scalar multiple of $u_{x^{-1} q_0 y}$,
and $x^{-1} q_0 y \in T_i$. Hence $e_{\lambda_i} u_x^{-1} u_{q_0} u_y =
\gamma\cdot e_{\lambda_i} u_s$ for one $s\in S_i$ and a scalar $\gamma
\not= 0$ which depends only on $\mu$ and $q_0$. So on the coset $Mq_0$
the map is $(f(aq_0))_{a\in M} \mapsto (\gamma_\mu\, \mu
(\varphi))_\mu$: a diagonal matrix, the map (\ref{chartransform}) for
$L = M$, and another diagonal matrix. Its complexity is at most $c(M)
+ 2|M|$, because the first diagonal matrix can be merged with the one
in (\ref{chartransform}). Different cosets $Mq_0$ produce different
quadruples $(i, x, y, s)$: given the quadruple, the coset of $q_0$ is
recovered from $x^{-1} q_0 y \in Ms$. So the blocks have disjoint sets
of rows and columns.

(4) Compose $\Psi$ with isomorphisms of minimal complexity of the
algebras $e_{\lambda_i} K^\alpha [T_i]$, which are isomorphic to
$K^{\beta_i} [T_i/M]$, onto products of matrix algebras, applied to
each of the $r_i^2$ entries,
and identify the matrices of size $r$ over $M_e (K)$ with $M_{re} (K)$,
which is a permutation.
\end{proof}

This is Clifford theory for an abelian normal subgroup
\cite{CurtisRe81}, written for a twisted group algebra and with an
operation count.

\subsection{The second step: the form is nondegenerate}

Now let $M$ be a normal elementary abelian $p$-subgroup of $Q$ on which
the form is nondegenerate. Then $|M| = d^2$, where $d$ is a power of
$p$. A subgroup $\Lambda$ of $M$ is called isotropic if the form is
trivial on $\Lambda$. By the linear algebra of alternating forms, the
maximal isotropic subgroups have order $d$, and such a subgroup
$\Lambda$ equals its orthogonal complement $\Lambda^\perp = \{ m\in M :
\la m, l\ra = 1 \mbox{ for all } l\in \Lambda \}$. More generally
$|\Delta^\perp| = |M|/|\Delta|$ for every subgroup $\Delta$ of $M$.

\begin{lemma}\label{heisenberg}
Fix a maximal isotropic subgroup $\Lambda$ of $M$, a character $\xi_0$
of $K^\alpha [\Lambda]$, and a set $R$ of representatives of the cosets
of $\Lambda$ in $M$ with $1\in R$.
\begin{enumerate}
\item The induced module $V = K^\alpha [M] \otimes_{K^\alpha [\Lambda]}
\xi_0$ has the basis $(u_r\otimes 1)_{r\in R}$. In this basis every
$u_m$ acts by a monomial matrix $E(m)$. For $l\in \Lambda$ the matrix
$E(l)$ is diagonal with the diagonal entries $\xi_r (u_l)$, where
$\xi_r$, $r\in R$, are the $d$ distinct characters of $K^\alpha
[\Lambda]$.
\item The map $E : K^\alpha [M] \rightarrow M_d (K)$ is an isomorphism
of algebras.
\item $L(E) \leq d\cdot c(\Lambda) + 2d^2$.
\end{enumerate}
\end{lemma}

\begin{proof}
(1) The algebra $K^\alpha [M]$ is a free right module over $K^\alpha
[\Lambda]$ with the basis $(u_r)_{r\in R}$. For $m\in M$ and $r\in R$
write $mr = r' l$ with $r'\in R$ and $l\in \Lambda$. Then $u_m u_r =
\alpha (m,r) \alpha (r',l)^{-1} u_{r'} u_l$, so the entry of $E(m)$ in
the row $r'$ and the column $r$ is $\alpha (m,r) \xi_0 (u_l) / \alpha
(r',l)$, and the other entries of that column vanish. For $l\in
\Lambda$ we have $u_l u_r = \la l, r\ra u_r u_l$, so $E(l)$ is diagonal
with the entries $\xi_r (u_l) = \la l, r\ra \xi_0 (u_l)$. The characters
$\la \cdot, r\ra$ of $\Lambda$, $r\in R$, are pairwise distinct: if two
of them agree, then $r r'^{-1} \in \Lambda^\perp = \Lambda$.

(2) Comparing the coefficients in $u_a x = x u_a$ we see that the
center of $K^\alpha [M]$ is spanned by the $u_m$ with $m\in M_0$. So
the center is $K$, and $K^\alpha [M]$ is a full matrix algebra of
dimension $d^2$. The map $E$ is a homomorphism of this simple algebra
to $M_d (K)$ which sends $1$ to $1$. Hence it is injective, and
bijective.

(3) Consider a coset $a\Lambda$ and $f = \sum_{l\in \Lambda} f_l
u_{al}$. Since $u_{al} = \alpha (a,l)^{-1} u_a u_l$, we have
$$ E(f) = E(a)\cdot \diag_{r\in R} \Big( \sum_{l\in \Lambda} f_l
\alpha (a,l)^{-1} \xi_r (u_l) \Big) . $$
The diagonal is the map (\ref{chartransform}) for $L = \Lambda$ applied
to the vector $(f_l \alpha (a,l)^{-1})_l$, at the cost $c(\Lambda) +
d$. The multiplication by the monomial matrix $E(a)$ from the left
scales the $d$ entries and moves them to the positions $(r',r)$ with
$r' \equiv ar$ modulo $\Lambda$. Different cosets fill disjoint sets of
positions. So $E$ is a direct sum of $d$ maps of complexity at most
$c(\Lambda) + 2d$.
\end{proof}

The next lemma is the heart of the proof. It describes the matrices
which normalize the group generated by the $E(m)$.

\begin{lemma}\label{weil}
Let $W$ be an invertible $d\times d$ matrix over $K$ and $g$ an
automorphism of the group $M$ such that
$$ W E(m) W^{-1} \in K^* \cdot E(g(m)) \hspace{0.3in}\mbox{for all }
m\in M. $$
Let $\Delta = \Lambda \cap g^{-1} (\Lambda)$ and $p^j = [\Lambda :
\Delta]$. Then, after a permutation of the rows and a permutation of
the columns, $W$ is a direct sum of $d/p^j$ blocks of size $p^j$, and
each block is the product of a diagonal matrix, the character table of
$C_p^j$ with its rows in some order, and a diagonal matrix. Hence
$$ L(W) \leq \frac{d}{p^j}\, c(C_p^j) + 2d \leq \kappa\, d\log d + 2d, $$
and the same bound holds for the transpose of $W$.
\end{lemma}

\begin{proof}
The automorphism $g$ preserves the form, because $W E(m) W^{-1}$ and $W
E(m') W^{-1}$ commute up to the same scalar as $E(m)$ and $E(m')$.
Hence $\Lambda_2 = g^{-1} (\Lambda)$ is a maximal isotropic subgroup.
For $m\in \Lambda_2$ the matrix $W E(m) W^{-1}$ is diagonal. So for
every standard basis vector $e_b$ the vector $w_b = W^{-1} e_b$ is a
common eigenvector of all $E(m)$, $m\in \Lambda_2$, and the $w_b$ form a
basis. We now determine these eigenvectors.

{\em The eigenspaces of $\Delta$.} The matrices $E(\delta)$, $\delta
\in \Delta$, are diagonal. By Lemma~\ref{heisenberg}, two basis vectors
$e_r$ and $e_{r'}$ have the same eigenvalues under all $E(\delta)$ if
and only if $\la \delta, r\ra = \la \delta, r'\ra$ for all $\delta\in
\Delta$, i.e. $r r'^{-1} \in \Delta^\perp$. So the standard basis is
partitioned into classes $B_1, \ldots, B_t$, which correspond to the
cosets of $\Delta^\perp$ in $M$. Each class has $[\Delta^\perp :
\Lambda] = [\Lambda : \Delta] = p^j$ elements, and $t = d/p^j$. The
common eigenspaces of the $E(\delta)$ are the coordinate subspaces $V_i$
spanned by the classes $B_i$.

{\em The action of $\Lambda_2$ on $V_i$.} For $m\in \Lambda_2$ the
matrix $E(m)$ commutes with all $E(\delta)$, since $\Delta \subseteq
\Lambda_2$ and $\Lambda_2$ is isotropic. So it preserves each $V_i$. It
is monomial, and it sends the line of $e_r$ to the line of $e_{r''}$
with $r'' \equiv mr$ modulo $\Lambda$. The stabilizer of a line in
$\Lambda_2$ is $\Lambda_2 \cap \Lambda = \Delta$, and $[\Lambda_2 :
\Delta] = p^j = |B_i|$. So the group $\Gamma = \Lambda_2/\Delta \cong
C_p^j$ permutes the lines of $B_i$ simply transitively.

{\em The eigenvectors.} The algebra $K^\alpha [\Lambda_2]$ is
commutative. Let $\xi$ be one of its characters and put $\tilde{E} (m)
= \xi (u_m)^{-1} E(m)$ for $m\in \Lambda_2$. Then $\tilde{E} (m)
\tilde{E} (m') = \tilde{E} (mm')$. On $V_i$ the matrices $\tilde{E}
(\delta)$, $\delta\in \Delta$, act by scalars $\chi_i (\delta)$, and
$\chi_i$ is a character of the group $\Delta$. Fix $b_0\in B_i$ and a
character $\theta_0$ of $\Lambda_2$ which extends $\chi_i$. For a
character $\eta$ of $\Gamma$ put
$$ v_\eta = \sum_{\gamma\in \Gamma} (\theta_0\eta) (m_\gamma)^{-1}\,
\tilde{E} (m_\gamma)\, e_{b_0}, $$
where $m_\gamma \in \Lambda_2$ is any representative of $\gamma$. This
is well defined: if $m_\gamma$ is replaced by $m_\gamma \delta$, then
$\tilde{E} (m_\gamma) e_{b_0}$ is multiplied by $\chi_i (\delta)$ and
the coefficient by $\chi_i (\delta)^{-1}$. We have $\tilde{E} (m)
v_\eta = (\theta_0\eta) (m) v_\eta$ for $m\in \Lambda_2$. The $p^j$
vectors $v_\eta$ belong to pairwise distinct characters of $\Lambda_2$,
so they form a basis of $V_i$ consisting of common eigenvectors, and
the common eigenspaces of the $E(m)$, $m\in \Lambda_2$, in $V_i$ are
the lines $K v_\eta$. Write $\tilde{E} (m_\gamma) e_{b_0} = s_\gamma
e_{\gamma\cdot b_0}$ with $s_\gamma \not= 0$. Then the coordinate of
$v_\eta$ at $\gamma\cdot b_0$ is $\eta (\gamma)^{-1}\cdot \theta_0
(m_\gamma)^{-1} s_\gamma$.

{\em Conclusion.} Each $w_b$ is a common eigenvector of the $E(m)$,
$m\in \Lambda_2$. So it lies in one $V_i$ and it is a multiple $t_b
v_\eta$ of one $v_\eta$. Since the $w_b$ form a basis, exactly $p^j$ of
them lie in each $V_i$, one on each line $K v_\eta$. Hence $W^{-1}$,
with its columns grouped accordingly and its rows grouped by the
classes $B_i$, is a direct sum of blocks
$$ \diag_\gamma \big( \theta_0 (m_\gamma)^{-1} s_\gamma \big)\cdot
\big( \eta (\gamma)^{-1} \big)_{\gamma, \eta} \cdot \diag (t_b) . $$
The inverse of such a block is
$$ \diag (t_b)^{-1} \cdot p^{-j} \big( \eta (\gamma) \big)_{\eta,\gamma}
\cdot \diag_\gamma \big( \theta_0 (m_\gamma)^{-1} s_\gamma
\big)^{-1}, $$
which is of the form claimed, since $(\eta (\gamma))_{\eta,\gamma}$ is
the character table of $\Gamma \cong C_p^j$. A block can be applied
with at most $c(C_p^j) + 2p^j$ operations, and $\frac{d}{p^j} c(C_p^j)
\leq \kappa\, d\log p^j \leq \kappa\, d \log d$ by (\ref{kappa}). The
transpose of a block is of the same form, because the transpose of the
character table of $C_p^j$ is again the character table, up to the
order of the rows and the columns.
\end{proof}

\begin{remark}
We have $j = 0$ if and only if $g$ preserves $\Lambda$, and then $W$ is
monomial. The matrices $W$ in the lemma form the normalizer of the
group generated by the matrices $E(m)$ and the scalars. Modulo this
group, it is the group of the automorphisms of $M$ which preserve the
form, a symplectic group. The lemma says that an element of the double
coset of the stabilizer of $\Lambda$ indexed by $j$ is a product of a
monomial matrix, a Fourier transform in $j$ of the coordinates, and a
monomial matrix. This is the Bruhat decomposition with respect to the
Siegel parabolic subgroup. Note that the lemma does not need $p$ to be
odd.
\end{remark}

\begin{lemma}\label{stepB}
Let the form on $M$ be nondegenerate, $E$ as in
Lemma~\ref{heisenberg}, and $S$ a set of representatives of the cosets
of $M$ in $Q$ with $1\in S$.
\begin{enumerate}
\item For every $s\in S$ there is an invertible matrix $W_s$, unique up
to a scalar, such that
$$ W_s E(m) W_s^{-1} = c_s (m)\, E(sms^{-1}) \hspace{0.3in}\mbox{for
all } m\in M, $$
where $c_s$ is defined in (\ref{conj}). We take $W_1 =
1$. Let $w_s \in K^\alpha [M]$ be the element with $E(w_s) = W_s$, and
let $z_s = w_s^{-1} u_s$.
\item The elements $z_s$ commute with $K^\alpha [M]$. They form a basis
of the centralizer $Z$ of $K^\alpha [M]$ in $K^\alpha [Q]$, and $z_s
z_t = \beta (s,t) z_r$ for $st = mr$, $m\in M$, $r\in S$, where $\beta
(s,t) \not= 0$ is determined by
$$ \beta (s,t)\, W_s W_t = \alpha (s,t) \alpha (m,r)^{-1} E(m) W_r . $$
So $Z$ is a twisted group algebra $K^\beta [Q/M]$.
\item The map $K^\alpha [M] \otimes Z \rightarrow K^\alpha [Q]$, $x
\otimes z \mapsto xz$, is an isomorphism of algebras. If $K^\alpha [M]$
is identified with $M_d (K)$ by $E$, then for $f\in K^\alpha [Q]$
$$ f = \sum_{s\in S} (A_s W_s) \otimes z_s,
\hspace{0.3in}
A_s = E\Big( \sum_{m\in M} f(ms) \alpha (m,s)^{-1} u_m \Big) . $$
\item We have
$$ L(K^\alpha [Q]) \leq n\, ( \kappa \log |M| + 4 ) + d^2 \cdot
L(K^\beta [Q/M]) . $$
\end{enumerate}
\end{lemma}

\begin{proof}
(1) The map $x \mapsto u_s x u_s^{-1}$ is an automorphism of the algebra
$K^\alpha [M] \cong M_d (K)$. By the theorem of Skolem and Noether it is
inner, given by a matrix $W_s$ which is unique up to a scalar. By
(\ref{conj}) it sends $E(m)$ to $c_s (m) E(sms^{-1})$.

(2) For $x\in K^\alpha [M]$ we have $z_s x z_s^{-1} = w_s^{-1} (u_s x
u_s^{-1}) w_s = x$. The elements $z_s \in K^\alpha [M] u_s$ are
linearly independent, because $K^\alpha [Q]$ is the direct sum of the
spaces $K^\alpha [M] u_s$. Since $K^\alpha [M]$ is a central simple
algebra, $K^\alpha [Q] \cong K^\alpha [M] \otimes Z$ by multiplication
(the double centralizer theorem). So $\dim Z = n/d^2 = |S|$, and the
$z_s$ form a basis of $Z$. The product $z_s z_t$ lies in $Z \cap
K^\alpha [M] u_{st} = Z\cap K^\alpha [M] u_r$. This intersection is the
line $K z_r$: if $x u_r\in Z$ with $x\in K^\alpha [M]$, then $x w_r z_r
\in Z$, so $x w_r$ commutes with $K^\alpha [M]$ and is a scalar. To
compute $\beta$, note that $u_s w_t^{-1} u_s^{-1} = w_s w_t^{-1}
w_s^{-1}$. Hence
$$ z_s z_t = w_s^{-1} u_s w_t^{-1} u_t = w_t^{-1} w_s^{-1} u_s u_t =
\alpha (s,t) \alpha (m,r)^{-1}\, w_t^{-1} w_s^{-1} u_m w_r z_r, $$
which gives the formula for $\beta$ after applying $E$. The cocycle
$\beta$ is normalized because $W_1 = 1$.

(3) The isomorphism is the double centralizer theorem again. The
formula follows from $f = \sum_s ( \sum_m f(ms) \alpha (m,s)^{-1} u_m )
u_s$ and $u_s = w_s z_s$.

(4) Consider the map $f\mapsto (A_s W_s)_{s\in S}$, followed by an
isomorphism of minimal complexity of $Z \cong K^\beta [Q/M]$ onto a
product of matrix algebras, applied for each of the $d^2$ positions of
the matrices to the vector indexed by $s\in S$. With the
identification $M_d (K) \otimes M_e (K) = M_{de} (K)$ this is an
isomorphism of $K^\alpha [Q]$ onto a product of matrix algebras, by
(3). For one $s$, the matrix $A_s$ costs $d\cdot c(\Lambda) + 2d^2$
operations by Lemma~\ref{heisenberg}; the scalars $\alpha (m,s)^{-1}$
are merged with the first diagonal matrix there. The map $A_s \mapsto
A_s W_s$ is the transpose of $W_s$ applied to each of the $d$ rows of
$A_s$. By Lemma~\ref{weil}, which applies with $g(m) = sms^{-1}$, this
costs at most $d (\kappa\, d \log d + 2d)$ operations. Since
$c(\Lambda) \leq \kappa\, d\log d$, the cost for one $s$ is at most
$$ 2\kappa\, d^2 \log d + 4d^2 = |M|\, (\kappa \log |M| + 4), $$
and there are $n/|M|$ elements $s$.
\end{proof}

The structure of the algebra in Lemma~\ref{stepB} is known: in the
language of characters it is the fully ramified case studied by Isaacs
\cite{Isaacs73}. The operation count rests on Lemma~\ref{weil}.

\subsection{Proof of Theorem~\ref{solvablegeneral}}

We use induction on $n = |Q|$. For $n = 1$ there is nothing to prove.
Let $n > 1$, and let $M$ be a minimal normal subgroup of $Q$. It is an
elementary abelian $p$-group. By Lemma~\ref{dichotomy} the form on $M$
is trivial or nondegenerate.

Suppose that the form is trivial. The groups $T_i/M$ in
Lemma~\ref{stepA} are solvable of order at most $n/|M|$. By
Lemma~\ref{stepA}, (\ref{kappa}) and the induction hypothesis,
\begin{eqnarray*}
L(K^\alpha [Q]) &\leq& n\, (\kappa \log |M| + 2) + \sum_i r_i^2\,
(\kappa + 4)\, |T_i/M| \log (n/|M|) \\
&=& n\, (\kappa \log |M| + 2) + (\kappa + 4)\, n \log (n/|M|) .
\end{eqnarray*}

Suppose that the form is nondegenerate. By Lemma~\ref{stepB} and the
induction hypothesis for $Q/M$,
$$ L(K^\alpha [Q]) \leq n\, (\kappa \log |M| + 4) + d^2\, (\kappa + 4)
\frac{n}{d^2} \log (n/|M|) . $$

In both cases
$$ L(K^\alpha [Q]) \leq n\, (\kappa \log |M| + 4) + (\kappa + 4)\, n\,
(\log n - \log |M|) \leq (\kappa + 4)\, n\log n, $$
because $|M| \geq 2$. This proves Theorem~\ref{solvablegeneral}, and
Theorem~\ref{solvable} follows by taking $K = \C$.

\subsection{Remarks}

\begin{remark}
The smallest example for the second step is the group $G = SL_2(\F_3)$
of order $24$, which is solvable but not supersolvable. Its center $M$
has order $2$, and the first step with this $M$ leads to the group
algebra of $G/M \cong A_4$ and to a twisted group algebra $\C^\beta
[A_4]$ whose cocycle is not trivial. The group $A_4$ has the minimal
normal subgroup $M'$ of order $4$, and the form of $\beta$ on $M'$ is
nondegenerate, since the preimage of $M'$ in $G$ is the quaternion
group. So $d = 2$ and $\C^\beta [A_4] \cong M_2 (\C) \otimes \C^{\beta'}
[C_3]$, which gives the three irreducible representations of degree
$2$ of $G$. An element of order $3$ does not preserve a subgroup
$\Lambda$ of order $2$ of $M'$, so $j = 1$ in Lemma~\ref{weil}, and the
intertwining matrices are products of diagonal matrices and the matrix
with the rows $(1, 1)$ and $(1, -1)$.
\end{remark}

\begin{remark}
The same induction gives the sharper bound $L(K^\alpha [Q]) \leq
\kappa\, n\log n + 4n\cdot \ell$, where $\ell$ is the largest number of
steps along a branch of the recursion. It is at most the number of the
prime factors of $n$, counted with multiplicity.
\end{remark}

\begin{remark}\label{boundedsolvable}
In the literature the complexity of the DFT is often measured in a
model where the constants of the straight-line program must have
absolute value at most $2$. Let $K = \C$, and suppose that the values
of $\alpha$ have absolute value $1$, which holds for group algebras.
Then the construction can be carried out so that all the constants
outside the DFTs of the elementary abelian groups have absolute value
at most $1$. We only sketch the argument. With $u_q^* = u_q^{-1}$ the
algebra $\C^\alpha [Q]$ is a $*$-algebra. The characters $\lambda$ in
Lemma~\ref{stepA} satisfy $|\lambda (u_m)| = 1$, so the diagonal
matrices and the cocycles $\beta$ there have entries of absolute value
$1$. The matrices $E(m)$ in Lemma~\ref{heisenberg} are monomial with
entries of absolute value $1$, hence unitary. Therefore the matrices
$W_s$ in Lemma~\ref{stepB} can be chosen unitary, and then $|\beta| =
1$. Finally, if a block $D' X D''$ of a unitary matrix $W_s$ in
Lemma~\ref{weil} is unitary, where $X$ is a character table of
$C_p^j$, then a short computation shows that the absolute values of
the entries of $D'$ are constant, and so are those of $D''$, with the
product $p^{-j/2}$. So one can take $D'$ with entries of absolute value
$1$ and $D''$ with entries of absolute value $p^{-j/2}$. The resulting
isomorphism is a DFT with respect to unitary representations.
Together with the bound of Baum, Clausen and Tietz \cite{BaumCl91b} for
the abelian DFTs, it follows that every solvable group has a DFT
of complexity $O(n\log n)$ in the model with constants of absolute value
at most $2$. By the lower bound of Baum and Clausen \cite{BaumCl91a},
this is optimal up to a constant factor in that model.
\end{remark}

We now prove Corollary~\ref{multiplication}.

\begin{proof}
Let $D$ be a DFT of $G$ as in Theorem~\ref{solvable}. To multiply $f$
and $g$ in $\C[G]$, we compute $D(f)$ and $D(g)$, multiply the $r$
pairs of blocks, and apply $D^{-1}$ to the result. By the Fourier
inversion formula,
$$ f(g) = \frac{1}{n} \sum_{i=1}^r d_i\, \tr\big( \rho_i (g^{-1})
\rho_i (f) \big), $$
the matrix of $D^{-1}$ is obtained from the transpose of the matrix of
$D$ by permutations of the rows and columns and by a multiplication
with a diagonal matrix. By the transposition principle, $L(D^{-1})
\leq L(D) + n$.
\end{proof}

\section{The group $SL_2(\F_q)$}\label{sl2sec}

\subsection{Notation}

Let $q$ be a power of a prime $p$, and $G = SL_2(\F_q)$. Let
$$ u(b) = \left( \begin{array}{cc} 1 & b\\ 0 & 1 \end{array} \right),
\hspace{0.2in}
t(a) = \left( \begin{array}{cc} a & 0\\ 0 & a^{-1} \end{array} \right),
\hspace{0.2in}
w = \left( \begin{array}{cc} 0 & 1\\ -1 & 0 \end{array} \right), $$
and $U = \{ u(b) : b\in \F_q \}$, $T = \{ t(a) : a\in \F_q^* \}$, $B =
TU$. Every element $g$ of $G$ can be written in exactly one of the
forms
$$ g = u(b)\, t(a) \hspace{0.2in} (g\in B), \hspace{0.4in}
g = u(b_1)\, t(a)\, w\, u(b_2) \hspace{0.2in} (g\not\in B). $$
This is the Bruhat decomposition. Indeed,
$$ u(b_1)\, t(a)\, w\, u(b_2) = \left( \begin{array}{cc} -b_1/a & a -
b_1 b_2/a\\ -1/a & -b_2/a \end{array} \right), $$
so the parameters can be read off from a matrix whose lower left entry
is not zero. We will use the relations
\begin{equation}\label{R1}
t(a) u(b) t(a)^{-1} = u(a^2 b), \hspace{0.3in} w\, t(a) = t(a^{-1})\, w,
\end{equation}
\begin{equation}\label{R2}
w\, u(c)\, w = u(-1/c)\, t(-1/c)\, w\, u(-1/c) \hspace{0.1in} (c\not=
0), \hspace{0.3in} w\, u(0)\, w = t(-1) .
\end{equation}

We fix a nontrivial character $\psi$ of the additive group of $\F_q$,
and let $\psi_x (b) = \psi (xb)$. The map $x\mapsto \psi_x$ is a
bijection from $\F_q$ to the characters of $U \cong (\F_q, +)$. Let
$\Nm$ and $\tr$ be the norm and the trace of the extension
$\F_{q^2}/\F_q$, and let $N_1 = \{ z\in \F_{q^2} : \Nm (z) = 1 \}$,
which is a cyclic group of order $q+1$. The norm $\F_{q^2}^*
\rightarrow \F_q^*$ is onto.

For $f\in \C[G]$, $a\in \F_q^*$ and $x, y\in \F_q$ let
\begin{eqnarray*}
F_a (x,y) &=& \sum_{b_1, b_2\in \F_q} f\big( u(b_1) t(a) w u(b_2) \big)\,
\psi (x b_1 + y b_2), \\
E_a (x) &=& \sum_{b\in \F_q} f\big( u(b) t(a) \big)\, \psi (xb) .
\end{eqnarray*}

\begin{lemma}\label{wiring}
Let $\rho$ be a representation of $G$ on a space with a basis $(e_r)$
such that $\rho (u(b)) e_r = \psi (x_r b) e_r$ for all $b\in \F_q$.
Then for all $r$ and $c$,
$$ \rho (f)_{rc} = \sum_{a\in \F_q^*} \rho (t(a)w)_{rc}\, F_a (x_r,
x_c) + \sum_{a\in \F_q^*} \rho (t(a))_{rc}\, E_a (x_r) . $$
\end{lemma}

\begin{proof}
We have $\rho (f) = \sum_g f(g) \rho (g)$. Since $\rho (u(b))$ is
diagonal,
\begin{eqnarray*}
\rho \big( u(b_1) t(a) w u(b_2) \big)_{rc} &=& \psi (x_r b_1)\, \rho
(t(a)w)_{rc}\, \psi (x_c b_2), \\
\rho \big( u(b) t(a) \big)_{rc} &=& \psi (x_r b)\, \rho (t(a))_{rc} .
\end{eqnarray*}
The lemma follows from the Bruhat decomposition.
\end{proof}

So the transform splits into the abelian DFTs which produce the numbers
$F_a (x,y)$ and $E_a (x)$, and, for every pair $(x,y)$, a linear map
from the vector $(F_a (x,y))_a$ to the entries of all the
representations at the position which belongs to the characters $\psi_x$
and $\psi_y$ of $U$. The whole point is the structure of this map.

\subsection{The principal series}

For a character $\chi$ of $\F_q^*$ let $V_\chi$ be the space of the
functions $\varphi : G\rightarrow \C$ such that $\varphi (u\, t(a)\, g)
= \chi (a) \varphi (g)$ for all $u\in U$, $a\in \F_q^*$ and $g\in G$.
The group $G$ acts on $V_\chi$ by $(\rho_\chi (g) \varphi) (h) = \varphi
(hg)$. This is the representation induced from the character $\chi$ of
$B$, of dimension $q+1$. A function in $V_\chi$ is determined by its
values at $1$ and at $w u(c)$, $c\in \F_q$, which are arbitrary. We
define a basis of $V_\chi$ by
$$ \begin{array}{llll}
\varphi_x : & \varphi_x (1) = 0, & \varphi_x (w u(c)) = \psi (xc) &
(x\in \F_q), \\
\varphi_\infty : & \varphi_\infty (1) = 1, & \varphi_\infty (w u(c)) =
0 . &
\end{array} $$

\begin{lemma}\label{principal}
In this basis:
\begin{enumerate}
\item $\rho_\chi (u(b)) \varphi_x = \psi (xb) \varphi_x$ for $x\in
\F_q$, and $\rho_\chi (u(b)) \varphi_\infty = \varphi_\infty$. So the
character $\psi_x$, $x\not= 0$, occurs exactly once in the restriction
of $V_\chi$ to $U$, and the space of the vectors fixed by $U$ is
spanned by $\varphi_0$ and $\varphi_\infty$.
\item $\rho_\chi (t(a)) \varphi_x = \chi (a)^{-1} \varphi_{x a^{-2}}$
for $x\in \F_q$, and $\rho_\chi (t(a)) \varphi_\infty = \chi (a)
\varphi_\infty$.
\item For $x, y\in \F_q$ the coefficient of $\varphi_x$ in $\rho_\chi
(t(a)w) \varphi_y$ is
$$ \rho_\chi (t(a)w)_{xy} = \frac{1}{q} \sum_{s\in \F_q^*} \chi (s)\,
\psi \big( a (ys + x/s) \big) . $$
The coefficient of $\varphi_\infty$ in $\rho_\chi (t(a)w) \varphi_y$ is
$\chi (a)$, and $\rho_\chi (t(a)w) \varphi_\infty = \frac{\chi
(-1/a)}{q} \sum_{x\in \F_q} \varphi_x$.
\end{enumerate}
\end{lemma}

\begin{proof}
(1) We have
$$ (\rho_\chi (u(b)) \varphi_x) (w u(c)) = \varphi_x (w u(c + b)) = \psi
(xb)\, \varphi_x (w u(c)) $$
and $(\rho_\chi (u(b)) \varphi_x) (1) = \varphi_x (u(b)) = 0$. The proof for $\varphi_\infty$ is similar.

(2) By (\ref{R1}), $w u(c) t(a) = t(a^{-1}) w u(ca^{-2})$. Hence
$(\rho_\chi (t(a)) \varphi_x) (w u(c)) = \chi (a)^{-1} \psi (x c
a^{-2})$ and $(\rho_\chi (t(a)) \varphi_x) (1) = \chi (a) \varphi_x (1)
= 0$. For $\varphi_\infty$ the value at $1$ is $\chi (a)$ and the
values at $w u(c)$ are $0$.

(3) Let $c\not= 0$. By (\ref{R1}) and (\ref{R2}),
$$ w u(c)\, t(a) w = t(a^{-1})\, w u(ca^{-2}) w = t(a^{-1})\, u(-a^2/c)\,
t(-a^2/c)\, w\, u(-a^2/c) . $$
So $(\rho_\chi (t(a)w) \varphi) (w u(c)) = \chi (-a/c)\, \varphi (w
u(-a^2/c))$ for $\varphi\in V_\chi$. For $c = 0$ we have $w t(a) w =
t(-a^{-1})$, so the value at $w$ is $\chi (-a^{-1}) \varphi (1)$. Hence
$\rho_\chi (t(a)w) \varphi_y$ takes the value $\chi (-a/c) \psi (-y
a^2/c)$ at $w u(c)$, $c\not= 0$, and the value $0$ at $w$. By the
Fourier inversion on $\F_q$, the coefficient of $\varphi_x$ in a
function $\varphi\in V_\chi$ is $\frac{1}{q} \sum_{c} \psi (-xc)
\varphi (w u(c))$, and the coefficient of $\varphi_\infty$ is $\varphi
(1)$. Therefore
$$ \rho_\chi (t(a)w)_{xy} = \frac{1}{q} \sum_{c\not= 0} \chi (-a/c)\,
\psi ( -xc - y a^2/c ), $$
and the substitution $c = -a/s$ gives the formula. The coefficient of
$\varphi_\infty$ is $(\rho_\chi (t(a)w) \varphi_y) (1) = \varphi_y
(t(a)w) = \chi (a)$. Finally the function $\rho_\chi (t(a)w)
\varphi_\infty$ vanishes at $1$ and at $w u(c)$, $c\not= 0$, and takes
the value $\chi (-1/a)$ at $w$. The function with the value $1$ at $w$
and $0$ elsewhere is $\frac{1}{q} \sum_x \varphi_x$.
\end{proof}

Note that Lemma~\ref{principal} holds for every $\chi$, including the
characters with $\chi^2 = 1$, where $V_\chi$ is reducible. If $x = 0$
or $y = 0$, the sum in (3) is a Gauss sum. Let $\tau (\chi) =
\sum_{s\in \F_q^*} \chi (s) \psi (s)$. Then
\begin{equation}\label{gauss}
\rho_\chi (t(a)w)_{x0} = \frac{\chi (ax) \tau (\chi^{-1})}{q},
\hspace{0.2in}
\rho_\chi (t(a)w)_{0y} = \frac{\chi (ay)^{-1} \tau (\chi)}{q}
\hspace{0.3in} (x, y\not= 0),
\end{equation}
and $\rho_\chi (t(a)w)_{00}$ is $(q-1)/q$ if $\chi = 1$, and $0$
otherwise.

\subsection{The cuspidal representations}

Let $\tilde{G} = GL_2(\F_q)$ and $h(x) = \diag (x, 1)$. For a character
$\theta$ of $\F_{q^2}^*$ with $\theta^q \not= \theta$ let $\pi_\theta$
be the cuspidal representation of $\tilde{G}$ attached to $\theta$. We
use the following classical facts \cite{Piatetski83,FultonHa91}.
\begin{enumerate}
\item[(C1)] $\pi_\theta$ is irreducible of dimension $q-1$. Its central
character is the restriction of $\theta$ to $\F_q^*$. It has no nonzero
vector fixed by $U$, and every irreducible representation of
$\tilde{G}$ without nonzero vectors fixed by $U$ is one of the
$\pi_\theta$.
\item[(C2)] On a non-scalar element with the characteristic polynomial
$X^2 - \sigma X + \delta$ the character of $\pi_\theta$ takes the value
$$ - \sum_{z\in \F_{q^2} :\ \tr z = \sigma,\ \Nm z = \delta} \theta
(z) . $$
\end{enumerate}
The sum in (C2) is empty if the polynomial has two distinct roots in
$\F_q$, it has the single term $\theta (s)$ for a double root $s$, and
the two terms $\theta (z)$ and $\theta (z^q)$ if the polynomial is
irreducible with the roots $z$ and $z^q$. Note that a non-scalar
$2\times 2$ matrix is determined up to conjugacy by its characteristic
polynomial.

\begin{lemma}\label{cuspidal}
The representation $\pi_\theta$ has a basis $(v_x)_{x\in \F_q^*}$ in
which, for the elements of $G$:
\begin{enumerate}
\item $\pi_\theta (u(b)) v_x = \psi (xb) v_x$;
\item $\pi_\theta (t(a)) v_y = \theta (a)^{-1} v_{y a^{-2}}$;
\item $\displaystyle \pi_\theta (t(a)w)_{xy} = -\frac{1}{q} \sum_{z\in
\F_{q^2} :\ \Nm (z) = x/y} \theta (z)\, \psi \big( a y\cdot \tr z
\big)$.
\end{enumerate}
\end{lemma}

\begin{proof}
By (C1) the restriction of $\pi_\theta$ to $U$ is a sum of $q-1$
nontrivial characters. The elements $h(x)$ normalize $U$ and permute
its nontrivial characters transitively, so each $\psi_x$, $x\not= 0$,
occurs exactly once. Let $v_1$ span the eigenspace of $\psi_1$, and let
$v_x = \pi_\theta (h(x))^{-1} v_1$. Since $h(x) u(b) h(x)^{-1} =
u(xb)$,
$$ \pi_\theta (u(b)) v_x = \pi_\theta (h(x))^{-1} \pi_\theta (u(xb))
v_1 = \psi (xb) v_x, $$
which is (1), and the $v_x$ form a basis. For (2) note that $t(a) =
a^{-1}\cdot h(a^2)$, so $\pi_\theta (t(a)) v_y = \theta (a)^{-1}
\pi_\theta (h(a^2) h(y)^{-1}) v_1 = \theta (a)^{-1} v_{y a^{-2}}$.

(3) Let $g\in \tilde{G}$ and $\pi_\theta (g) v_y = \sum_{x'}
\pi_\theta (g)_{x'y} v_{x'}$. Applying $\pi_\theta (h(x))$ we get
$\pi_\theta (h(x) g h(y)^{-1}) v_1 = \sum_{x'} \pi_\theta (g)_{x'y}
v_{x'/x}$. So $\pi_\theta (g)_{xy}$ is the coefficient of $v_1$ in
$\pi_\theta (g') v_1$, where $g' = h(x) g h(y)^{-1}$. The projection
onto the line $\C v_1$ along the other basis vectors is $P =
\frac{1}{q} \sum_{b} \psi (-b) \pi_\theta (u(b))$, and the coefficient
is the trace of $P \pi_\theta (g')$. Hence, if $\chi_\theta$ denotes the
character of $\pi_\theta$,
$$ \pi_\theta (g)_{xy} = \frac{1}{q} \sum_{b\in \F_q} \psi (-b)\,
\chi_\theta \big( u(b)\, h(x)\, g\, h(y)^{-1} \big) . $$
For $g = t(a)w$ we have
$$ u(b)\, h(x)\, t(a) w\, h(y)^{-1} = \left( \begin{array}{cc} -b/(ay)
& xa\\ -1/(ay) & 0 \end{array} \right), $$
a non-scalar matrix with the trace $-b/(ay)$ and the determinant
$x/y$. With $\sigma = -b/(ay)$ and (C2),
$$ \pi_\theta (t(a)w)_{xy} = -\frac{1}{q} \sum_{\sigma\in \F_q} \psi
(ay\sigma) \sum_{\tr z = \sigma,\ \Nm z = x/y} \theta (z) =
-\frac{1}{q} \sum_{\Nm (z) = x/y} \theta (z)\, \psi (ay\cdot \tr z) . $$
\end{proof}

Let $\sigma_\theta$ be the restriction of $\pi_\theta$ to $G$, and
$\theta_1$ the restriction of $\theta$ to $N_1$. Note that $\theta^q
\not= \theta$ if and only if $\theta_1 \not= 1$, because $z\mapsto
z^{q-1}$ maps $\F_{q^2}^*$ onto $N_1$.

The formula in Lemma~\ref{principal} (3) can be written as a sum of
$\chi (s) \psi (a y (s + s'))$ over the pairs $(s, s')$ with $s s' =
x/y$. So the principal series and the cuspidal representations are the
two cases, split and non-split, of one formula: a sum over the elements
of norm $x/y$ in the quadratic algebra $\F_q\times \F_q$ or $\F_{q^2}$.

\subsection{A full set of irreducible representations}

Let $\X$ be a set of representatives of the characters of $\F_q^*$
modulo $\chi \mapsto \chi^{-1}$. Let $\Theta$ be a set of characters of
$\F_{q^2}^*$ whose restrictions to $N_1$ represent the nontrivial
characters of $N_1$ modulo $\theta_1\mapsto \theta_1^{-1}$. Then $|\X|
+ |\Theta| \leq q+1$.

\begin{lemma}\label{fullset}
\begin{enumerate}
\item The representations $V_\chi$ and $\sigma_\theta$ are multiplicity
free. Every irreducible constituent of $V_\chi$ is spanned by the
vectors $\varphi_x$, $x\not= 0$, which it contains, together with its
vectors fixed by $U$. Every irreducible constituent of $\sigma_\theta$
is spanned by the vectors $v_x$ which it contains. Every $\varphi_x$,
$x\not= 0$, and every $v_x$ lies in exactly one constituent.
\item The irreducible constituents of the $V_\chi$, $\chi\in \X$, and
of the $\sigma_\theta$, $\theta\in \Theta$, are pairwise inequivalent,
and every irreducible representation of $G$ is equivalent to one of
them.
\end{enumerate}
\end{lemma}

\begin{proof}
We first prove (2), and that the representations are multiplicity
free. Consider the principal series. By Mackey's theorem, with the two
double cosets $B$ and $BwB$, $B\cap wBw^{-1} = T$ and $w t(a) w^{-1} =
t(a^{-1})$, the dimension of the space of the homomorphisms from
$V_\chi$ to $V_{\chi'}$ is $1$ if $\chi' = \chi$, plus $1$ if $\chi' =
\chi^{-1}$. So for $\chi\not= \chi'$ in $\X$ the representations
$V_\chi$ and $V_{\chi'}$ have no common constituent, and $V_\chi$ is
multiplicity free, since the dimension is at most $2$.

Now consider the cuspidal representations. By (C1) and (C2) the
character of $\sigma_\theta$ at $g\in G$ is $(q-1)\theta_1 (\pm 1)$ at
$\pm 1$, $-\theta_1 (\pm 1)$ at $\pm u$ with $u\not= 1$ unipotent, $0$
at the elements with eigenvalues in $\F_q \setminus \{\pm 1\}$, and $-
(\theta_1 (z) + \theta_1 (z^{-1}))$ at the elements with eigenvalues $z,
z^{-1} \in N_1 \setminus \{\pm 1\}$. It depends only on the pair
$\{\theta_1, \theta_1^{-1}\}$. The numbers of the elements of these
kinds are $1$ and $q^2 - 1$ for each sign, and $q(q-1)$ for each pair
$\{ z, z^{-1}\}$ of the last kind. Let $q$ be odd, and let $e =
\sum_{\pm} \theta_1 (\pm 1) \theta_1' (\pm 1)$. Since $\sum_{z\in N_1}
\theta_1 (z) \theta_1' (z)^{\mp 1}$ is $q+1$ if $\theta_1 =
\theta_1'^{\pm 1}$ and $0$ otherwise, the inner product of the
characters of $\sigma_\theta$ and $\sigma_{\theta'}$, multiplied by
$n$, is
$$ \big( (q-1)^2 + (q^2 - 1) \big)\, e + q(q-1) \big( (q+1)\, \epsilon
- 2e \big) = n\, \epsilon , $$
where $\epsilon$ is the number of the signs with $\theta_1 =
\theta_1'^{\pm 1}$. For $q$ even the same computation holds with $e =
1$ and only one sign. So for $\theta \not= \theta'$ in $\Theta$ there
is no common constituent, and $\sigma_\theta$ is multiplicity free,
since the inner product of its character with itself is $\epsilon \leq
2$.

A constituent of $V_\chi$ has a nonzero homomorphism of $B$-modules to
$\chi$ by Frobenius reciprocity, so it contains a nonzero vector fixed
by $U$, while $\sigma_\theta$ contains none. So a constituent of
$V_\chi$ is not equivalent to a constituent of $\sigma_\theta$.

Let $\rho$ be an irreducible representation of $G$. If $\rho$ has a
nonzero vector fixed by $U$, then $T$ acts on the space of these
vectors, since it normalizes $U$, and an eigenvector of $T$ gives a
nonzero homomorphism of $B$-modules from $\rho$ to some character
$\chi$. So $\rho$ is a constituent of $V_\chi$. If $\chi^2 \not= 1$,
then $V_\chi$ and $V_{\chi^{-1}}$ are irreducible and equivalent by the
first paragraph. If $\rho$ has no nonzero vector fixed by $U$, take an
irreducible representation $\pi$ of $\tilde{G}$ whose restriction to
$G$ contains $\rho$. By Clifford's theorem this restriction is a sum
of conjugates of $\rho$ under $\tilde{G}$. Since $\tilde{G}$ is
generated by $G$ and the elements $h(x)$, which normalize $U$, none of
the conjugates has a nonzero vector fixed by $U$. So $\pi$ is
equivalent to some $\pi_\theta$ by (C1), and $\sigma_\theta$ is
equivalent to $\sigma_{\theta'}$ for the $\theta'\in \Theta$ with
$\theta_1' = \theta_1^{\pm 1}$, because the characters are equal.

(1) A subrepresentation is stable under $U$, hence it is the direct
sum of its isotypic components for $U$. A nontrivial character $\psi_x$
has multiplicity one in $V_\chi$ and in $\sigma_\theta$ by
Lemma~\ref{principal} and Lemma~\ref{cuspidal}. So the component for
$\psi_x$ of a subrepresentation is zero or the line spanned by
$\varphi_x$, respectively $v_x$, and $\sigma_\theta$ has no nonzero
vector fixed by $U$. Since the decomposition of a multiplicity free
representation into irreducible subrepresentations is unique, each
$\varphi_x$, $x\not= 0$, and each $v_x$ lies in exactly one of them.
\end{proof}

Let $\R$ be the set of all the irreducible constituents of the
$V_\chi$, $\chi\in \X$, and of the $\sigma_\theta$, $\theta\in \Theta$,
each of them with the following basis: the vectors $\varphi_x$ or $v_x$
which it contains, and for a constituent of $V_\chi$ in addition a
basis of its space of vectors fixed by $U$. By
Lemma~\ref{fullset}, $\R$ is a full set of irreducible matrix
representations of $G$, all diagonal on $U$. The matrix of $V_\chi$ in
the union of these bases is block diagonal with the members of $\R$ as
blocks, and likewise for $\sigma_\theta$ in the basis $(v_x)$. In
particular, the entries of the members of $\R$ at a position which
belongs to two nontrivial characters $\psi_x$ and $\psi_y$ of $U$ are
exactly the entries $(x,y)$ of the matrices of $\rho_\chi$ and
$\sigma_\theta$ given by Lemma~\ref{principal} and
Lemma~\ref{cuspidal}; an entry which joins two different constituents
is zero. No case distinction between irreducible and reducible
$V_\chi$ or $\sigma_\theta$ is needed.

The classification of the irreducible representations of $SL_2(\F_q)$
is of course classical. Lemma~\ref{fullset} only arranges it in the
form which we need.

\subsection{Proof of Theorem~\ref{sl2}}

We describe a linear straight-line program in three steps. Its outputs
are all the entries of the matrices $\rho (f)$, $\rho\in \R$.

{\em Step 1.} Compute $F_a (x,y)$ for all $a\in \F_q^*$ and $x, y\in
\F_q$, and $E_a (x)$ for all $a$ and $x$. For each $a$ this is one DFT
of the group $U\times U$, which consists of $2q$ DFTs of $U$, and one
more DFT of $U$. The cost is $(q-1)(2q+1)\, c_+ (q)$.

{\em Step 2.} This step computes the entries at the positions which
belong to two nontrivial characters of $U$. Fix $x, y\in \F_q^*$, and
let
$$ \hat{F} (c) = \sum_{a\in \F_q^*} F_a (x,y)\, \psi (ac),
\hspace{0.3in} c\in \F_q . $$
This is one DFT of the additive group of $\F_q$, with the input $0$ at
$a = 0$, and costs at most $c_+ (q)$. By Lemma~\ref{wiring},
Lemma~\ref{principal} and Lemma~\ref{cuspidal}, the entries which we
want are
\begin{eqnarray*}
\rho_\chi (f)_{xy} &=& \sum_{a} \rho_\chi (t(a)w)_{xy}\, F_a (x,y) +
\sum_{a :\ a^2 = y/x} \chi (a)^{-1} E_a (x), \\
\sigma_\theta (f)_{xy} &=& \sum_{a} \sigma_\theta (t(a)w)_{xy}\, F_a
(x,y) + \sum_{a :\ a^2 = y/x} \theta (a)^{-1} E_a (x),
\end{eqnarray*}
for $\chi\in \X$ and $\theta\in \Theta$. Exchanging the order of the
summations in the first sums, we get
\begin{equation}\label{batchP}
\sum_{a} \rho_\chi (t(a)w)_{xy}\, F_a (x,y) = \frac{1}{q} \sum_{s\in
\F_q^*} \chi (s)\cdot \hat{F} \big( ys + x/s \big),
\end{equation}
\begin{equation}\label{batchC}
\sum_{a} \sigma_\theta (t(a)w)_{xy}\, F_a (x,y) = -\frac{\theta
(z_0)}{q} \sum_{\nu\in N_1} \theta_1 (\nu)\cdot \hat{F} \big( y\cdot
\tr (z_0\nu) \big),
\end{equation}
where $z_0$ is a fixed element of norm $x/y$, so that the elements of
norm $x/y$ are the elements $z_0 \nu$, $\nu\in N_1$.

The right hand side of (\ref{batchP}), for all the characters $\chi$ of
$\F_q^*$ at once, is the DFT of the cyclic group $\F_q^*$ applied to the
vector $s\mapsto \hat{F} (ys + x/s)$, whose entries are copies of
entries of $\hat{F}$. The right hand side of (\ref{batchC}), for all
the characters $\theta_1$ of $N_1$ at once, is the DFT of the cyclic
group $N_1$ applied to the vector $\nu \mapsto \hat{F} (y\cdot \tr
(z_0\nu))$, followed by one multiplication for each $\theta$. So for
this pair $(x,y)$ we need one DFT of $(\F_q, +)$, one of $\Z/(q-1)$ and
one of $\Z/(q+1)$, and for each of the at most $q+1$ outputs one
multiplication by a constant and at most two terms $\chi (a)^{-1} E_a
(x)$ or $\theta (a)^{-1} E_a (x)$, which is at most $5$ operations.
Summing over the $(q-1)^2$ pairs, the cost of Step 2 is at most
$$ (q-1)^2 \big( c_+ (q) + c(q-1) + c(q+1) \big) + 5 (q-1)^2 (q+1) . $$

{\em Step 3.} This step computes the entries at the positions which
involve a basis vector fixed by $U$. They occur only in the
constituents of the $V_\chi$. For each $\chi\in \X$ they are entries of
the matrix of $V_\chi$ in the basis which consists of the $\varphi_x$,
$x\not= 0$, and two vectors $\eta_1, \eta_2$ fixed by $U$. There are
$4(q-1)$ entries with exactly one index in $\{\eta_1, \eta_2\}$, and
$4$ with both. By Lemma~\ref{wiring}, each entry of the first kind is a
linear combination of the $q-1$ numbers $F_a (0,x)$ or $F_a (x, 0)$;
the terms with $E_a$ vanish, because $\rho_\chi (t(a))$ preserves both
the space of the vectors fixed by $U$ and the span of the $\varphi_x$,
$x\not= 0$. Each entry of the second kind is a linear combination of
the $2(q-1)$ numbers $F_a (0,0)$ and $E_a (0)$. We compute these linear
combinations directly. Since $|\X| \leq (q+1)/2$, the cost is at most
$$ |\X|\cdot \big( 4(q-1)(2q-3) + 4(4q-5) \big) \leq 4q^3 + 2q^2 - 6q -
4 . $$

Adding up, we have $(q-1)(2q+1) + (q-1)^2 = 3q(q-1)$ DFTs of the
additive group of $\F_q$, and $5(q-1)^2(q+1) + 4q^3 + 2q^2 - 6q - 4
\leq 9q^3$. Hence
$$ L(D) \leq 3q(q-1)\, c_+ (q) + (q-1)^2 \big( c(q-1) + c(q+1) \big) +
9q^3 . $$
The program is correct by Lemma~\ref{wiring} and
Lemmas~\ref{principal}--\ref{fullset}: every entry of every $\rho\in
\R$ is produced in Step 2 or in Step 3.

For the last statement of the theorem, note that the additive group of
$\F_q$ is isomorphic to $C_p^k$ if $q = p^k$, so $c_+ (q) \leq \kappa\,
q\log q$ by (\ref{kappa}), and $c(m) = O(m\log m)$ for all $m$. This
completes the proof of Theorem~\ref{sl2}.

\subsection{Remarks}

\begin{remark}
We now prove Corollary~\ref{psl2}. If $q$ is even, then $PSL_2(\F_q) =
SL_2(\F_q)$. Let $q$ be odd, $\bar{G} = G/\{\pm 1\}$, and let $S$ be a
set of representatives of the cosets of $\{\pm 1\}$ in $G$. For a
function $\bar{f}$ on $\bar{G}$ define $f$ on $G$ by $f(s) =
\bar{f} (\bar{s})$ for $s\in S$, and $f = 0$ outside $S$. For $\rho
\in \R$ with $\rho (-1) = 1$ we have $\rho (f) = \sum_{s\in S}
\bar{f} (\bar{s}) \rho (s)$. These $\rho$ form a full set of
irreducible representations of $\bar{G}$. So it is enough to feed the
inputs to the positions in $S$ and zeros elsewhere, to run the program
of Theorem~\ref{sl2}, and to keep the outputs for the representations
which are trivial on $-1$.
\end{remark}

\begin{remark}
Any other basis in which $U$ acts diagonally differs from ours by
scalars on the vectors $\varphi_x$ and $v_x$, and by a change of basis
in the spaces of the vectors fixed by $U$. The first only multiplies
the outputs of Step 2 by constants, which can be merged with the
multiplications already counted, and both change only the coefficients
in Step 3. So the bound of Theorem~\ref{sl2} holds for every full set
of irreducible matrix representations which are diagonal on $U$. For an
arbitrary full set of irreducible matrix representations, one has to
add a change of basis in each block, which costs $O(q^{\omega + 1 +
\epsilon})$ operations in total. This gives the exponent $(\omega +
1)/3$, which is less than $\omega/2$ if $\omega > 2$.
\end{remark}

\begin{remark}\label{twolinear}
Lafferty and Rockmore \cite{LaffertyRo92} consider the model in which
the constants have absolute value at most $2$, and their question is
about the least complexity of a DFT of $SL_2(\F_q)$ in this model,
over all the choices of the bases. Our program stays within this model
up to terms of lower order. The constants in Step 2 are $1/q$,
$-\theta (z_0)/q$ and roots of unity. In Step 3, if $V_\chi$ is
irreducible and we take $\eta_1 = \varphi_0$ and $\eta_2 =
\varphi_\infty$, the coefficients have absolute value $1$, $1/q$ or
$q^{-1/2}$ by Lemma~\ref{principal} and (\ref{gauss}). For the at most
two reducible $V_\chi$, the vectors $\eta_1$ and $\eta_2$ can be chosen
so that the coefficients are bounded by a polynomial in $q$. A
multiplication by a constant of absolute value at most $2^j$ can be
replaced by a multiplication by a constant of absolute value at most
$1$ and $j$ doublings, so these $O(q^2)$ multiplications cost $O(q^2
\log q)$ operations. With the abelian DFTs of \cite{BaumCl91b}, which
use constants of absolute value at most $2$, we obtain a DFT of
$SL_2(\F_q)$ of complexity $O(q^3\log q)$ in the model with constants
of absolute value at most $2$, for odd and for even $q$.
\end{remark}

\begin{remark}
Theorem~\ref{sl2} does not make the multiplication in $\C[G]$
quasi-linear. By the argument in the proof of
Corollary~\ref{multiplication}, two elements of $\C[SL_2(\F_q)]$ can be
multiplied with $O(n\log n) + O(q\cdot M(q))$ operations, and the
second term dominates for every known bound of $\omega$. The exponent
of the multiplication obtained in this way is $(\omega + 1)/3$, which
is $13/12$ if $\omega = 9/4$ \cite{OpenAI26b}.
\end{remark}

\begin{remark}
The algorithm of Lafferty and Rockmore also uses the Bruhat
decomposition, and for the principal series it uses one fast Fourier
transform over $T$ for each of about $q^3$ triples. The differences in
our algorithm are the following. The DFT of $U\times U$ is done first,
so that only $(q-1)^2$ pairs $(x,y)$ remain. For a fixed pair the sum
over $a$ is done before the sum over $s$ or $\nu$, as an additive DFT,
and then the dependence on the representation is through a single
cyclic DFT. The same works for the cuspidal representations, over the
group $N_1$.
\end{remark}

\section{Computer verification}\label{experiments}

Both constructions have been implemented in Python. The purpose of the
programs is to check the proofs on small groups, not to compute
Fourier transforms fast. The arithmetic is exact: instead of $\C$ we
use a prime field $\F_\ell$, where $\ell$ is a prime of about $20$ bits
such that $\F_\ell$ contains the roots of unity which are needed. A
circuit is represented as a sequence of sparse matrices over $\F_\ell$
whose product is the transform, and its size is the number of additions
plus the number of multiplications by constants different from $\pm 1$
in these matrices. The cyclic DFTs of prime length are built by Rader's
reduction, and they are not optimized.

\subsection{Solvable groups}

The input of the program is the multiplication table of a group, with
the elements in a random order. The program follows the recursion in
the proof of Theorem~\ref{solvablegeneral}. It does not assume
Lemma~\ref{weil}: it computes each matrix $W_s$ by linear algebra and
then searches for the factorization predicted by the lemma. A block
which is not of the predicted form would be kept as a dense matrix and
counted as such. This never happened. For each group the program
checks that the product of the sparse matrices is an isomorphism of
algebras: it is multiplicative on random pairs of elements, it maps $1$
to $1$, and it is injective. For groups of order greater than $700$
the last test is replaced by a test of the trace of the regular
representation on a random element.

We ran the program on all the $1046$ solvable groups of order at most
$100$, taken from the library of small groups of GAP. All the circuits
passed the tests. The ratio of the size of the circuit to $n\log n$ has
the median $1.17$, it is at most $2.09$ for $90\%$ of the groups, and
its maximum is $8.63$. The maximum is attained for the cyclic group of
order $47$, where the circuit is our DFT of prime length. Only $23$ of
these groups need the second step, all of them with $d = 2$. To test
the second step with larger $d$, we ran the program on groups with
extraspecial sections. In Table~\ref{solvableresults},
$p^{1+2k} : H$ denotes a semidirect product of an extraspecial group of
order $p^{1+2k}$ (of minus type if $p = 2$) with a group $H$ of
automorphisms which acts trivially on its center and irreducibly on
the quotient by the center. The last
column but two gives the sizes $p^j$ of the Fourier blocks which were
found in the matrices $W_s$. The sizes of the circuits depend slightly
on the random order of the elements.

\begin{table}[h]
\begin{center}
\begin{tabular}{|l|r|r|l|r|r|}
\hline
group & $n$ & $d$ & block sizes & size & size$/(n\log n)$ \\
\hline
$SL_2(\F_3) = 2^{1+2} : 3$ & 24 & 2 & 2 & 124 & 1.13 \\
$2^{1+4}_- : 5$ & 160 & 4 & 4 & 1316 & 1.12 \\
$2^{1+6}_- : 9$ & 1152 & 8 & 8 & 12232 & 1.04 \\
$2^{1+8}_- : 17$ & 8704 & 16 & 4, 8, 16 & 126348 & 1.11 \\
$3^{1+2} : Q_8$ & 216 & 3 & 3 & 2400 & 1.43 \\
$3^{1+4} : 10$ & 2430 & 9 & 9 & 44819 & 1.64 \\
$5^{1+2} : SL_2(\F_3)$ & 3000 & 5 & 2, 5 & 61340 & 1.77 \\
$7^{1+2} : 8$ & 2744 & 7 & 7 & 67580 & 2.16 \\
$11^{1+2} : 12$ & 15972 & 11 & 11 & 618268 & 2.77 \\
$GL_2(\F_3) \wr C_2$ & 4608 & 4 & 2, 4 & 58560 & 1.04 \\
\hline
\end{tabular}
\end{center}
\caption{Circuits for some solvable groups which need the second step.
Here $d$ is the largest degree of a matrix algebra $M_d$ in a second
step.}\label{solvableresults}
\end{table}

\subsection{The group $SL_2(\F_q)$}

For the primes $3\leq q\leq 19$, the straight-line program in the proof
of Theorem~\ref{sl2} was built as a product of sparse matrices over
$\F_\ell$, where $\ell \equiv 1$ modulo $p(q^2-1)$, and compared entry
by entry with the matrix of the DFT with respect to the set $\R$,
computed from the definition. All the formulas of Section~\ref{sl2sec}
are identities in the ring generated by the roots of unity of order
$p(q^2-1)$ and $1/n$, so they can be checked after reduction modulo a
prime ideal. The two matrices are equal in all cases.
Table~\ref{sl2results} shows the sizes of the circuits. In addition,
Lemmas~\ref{wiring}--\ref{fullset} and the identities (\ref{batchP})
and (\ref{batchC}) were checked for all the prime powers $q\leq 13$,
including $q = 4, 8, 9$. A second program starts from a multiplication
table of the group, recovers the subgroups $U$ and $T$ and the field
from the table, and writes down a circuit by the formulas of
Section~\ref{sl2sec}, with some savings in the abelian transforms. It was run for all the prime powers $q\leq 19$,
and for $PSL_2(\F_q)$ with $q\leq 25$. In each case the transform was
checked by comparing the product of two random elements of the group
ring, computed through the transform, with the product computed from
the definition.

\begin{table}[h]
\begin{center}
\begin{tabular}{|r|r|r|r|r|r|r|}
\hline
$q$ & $n$ & Step 1 & Step 2 & Step 3 & total & total$/(n\log n)$ \\
\hline
3 & 24 & 112 & 104 & 34 & 250 & 2.27 \\
5 & 120 & 1056 & 1080 & 246 & 2382 & 2.87 \\
7 & 336 & 4320 & 4224 & 834 & 9378 & 3.33 \\
11 & 1320 & 27600 & 26720 & 3906 & 58226 & 4.26 \\
13 & 2184 & 38880 & 46632 & 6654 & 92166 & 3.80 \\
17 & 4896 & 94080 & 106976 & 15944 & 217000 & 3.62 \\
19 & 6840 & 160056 & 176328 & 22842 & 359226 & 4.12 \\
\hline
\end{tabular}
\end{center}
\caption{The size of the circuit of Theorem~\ref{sl2}, as
constructed and verified by the program.}\label{sl2results}
\end{table}

The ratio in the last column is not monotone, because the sizes of
our cyclic DFTs of lengths $q$, $q-1$ and $q+1$ depend on the
factorizations of these numbers. In all cases the total is below the
bound of Theorem~\ref{sl2} evaluated with the sizes of the cyclic DFTs
which were used.

\section{Discussion}\label{discussion}

In this paper, we showed that the solvable groups and the groups
$SL_2(\F_q)$ and $PSL_2(\F_q)$ have Fourier transforms of linear
complexity $O(n\log n)$, without any assumption on the exponent of
matrix multiplication. Several questions remain.

Firstly, our results are non-uniform. How fast can the straight-line
programs be constructed, from a multiplication table of the group or
from a set of generators? For supersolvable groups this question was
studied by Baum and Clausen \cite{BaumCl94}, and for solvable groups by
Clausen and M\"{u}ller \cite{ClausenMu04}.

Secondly, the representations in Theorem~\ref{solvable} are those
which the recursion produces. Does every solvable group have a DFT of
complexity $O(n\log n)$ with respect to representations which are
adapted to a chain of subgroups?

Thirdly, can the two results be combined and extended? The recursion
of Section~\ref{solvablesec} applies to a solvable normal subgroup of
an arbitrary group, and reduces the problem to twisted group algebras
of smaller groups. A natural next case is the class of groups whose
non-abelian composition factors are of type $PSL_2(\F_q)$. For the
groups of Lie type of higher rank, starting with $GL_3(\F_q)$ and
$SL_3(\F_q)$, the role of the two tori in Section~\ref{sl2sec} should
be played by all the maximal tori, in view of the theorem of Curtis
\cite{Curtis93} mentioned in Section~\ref{previous}.

Finally, the main question remains open: does every finite group have a
DFT of linear complexity $O(n\log^c n)$ for an absolute constant $c$?
Our results give some evidence that fast matrix multiplication is not
essential for this problem. If the claim $\omega = 9/4$ of
\cite{OpenAI26b} is confirmed, then an affirmative answer cannot come
from bounds of the form $O(n^{\omega/2+\epsilon})$.

\section*{Acknowledgments}

The proofs in this paper were found, and the programs of
Section~\ref{experiments} were written, with the help of an AI system.

\end{document}